\documentclass[aps,superscriptaddress,onecolumn,11pt]{revtex4-2}

\usepackage{graphicx} 

\usepackage{braket, mathtools, amssymb, bbm, amsmath, mathrsfs, bm, hyperref, color, amsthm, xspace, comment}

\usepackage{amsmath,amssymb,amsfonts,bbm,graphicx,times}
\usepackage[dvipsnames]{xcolor}
\usepackage{braket}
\usepackage[normalem]{ulem}
\usepackage{enumitem}

\newcommand{\ketbra}[2]{\ensuremath{| \: #1 \:\rangle \hspace{-2pt} \langle \: #2 \:  |}}

\newcommand{\llrr}[1]{\ensuremath{\left( #1\right)}}

\DeclareMathOperator{\Tr}{Tr} 
\newcommand{\ketbrasub}[3]{\ensuremath{|#1\rangle\langle#2|_{#3}}}
\newcommand{\mbar}{\mathord{\mkern-1mu\vcenter{\hbox{\text{-}}}\mkern-1mu}}

\newtheorem*{theoremnon}{Theorem}
\newtheorem{lemma}{Lemma}

\renewcommand{\phi}{\varphi}
\renewcommand{\epsilon}{\varepsilon}
\renewcommand{\rho}{\varrho}

\usepackage{units}

\begin{document}
\title{Generalized GKLS embedding of non-Markovian dynamics via pseudomodes}
\author{Andrea Smirne}
\affiliation{Dipartimento di Fisica ``Aldo Pontremoli'', Universit{\`a} degli Studi di Milano, Via Celoria 16, 20133 Milano-Italy}
\affiliation{Istituto Nazionale di Fisica Nucleare, Sezione di Milano, Via Celoria 16, 20133 Milano-Italy}
\author{Bassano Vacchini}
\affiliation{Dipartimento di Fisica ``Aldo Pontremoli'', Universit{\`a} degli Studi di Milano, Via Celoria 16, 20133 Milano-Italy}
\affiliation{Istituto Nazionale di Fisica Nucleare, Sezione di Milano, Via Celoria 16, 20133 Milano-Italy}

\begin{abstract}
We provide a fully algebraic derivation of an equivalence theorem that establishes the conditions under which a non-Markovian reduced dynamics induced by a given physical environment can be exactly reproduced by an alternative fictitious environment described as a collection of a few harmonic modes, known as pseudomodes, damped by dissipative terms. The proposed proof allows for an explicit dissipative contribution acting directly on the system, as well as for the inclusion of non-GKLS dissipators for the pseudomodes and non-Hermitian couplings between the system and the fictitious environment.
Our results offer an alternative derivation of recent advances in the implementation of the pseudomode technique for the description of arbitrary realistic reduced dynamics. The algebraic proof sheds light on the structure of the generator governing the dynamics of the unphysical pseudomodes and elucidates the role of the non-Hermitian Hamiltonian in constructing the equivalent dynamics. We further provide simple examples of explicit realizations of pseudomode networks, offering a self-contained presentation of the proposed strategy.
Our analysis contributes to clarifying the scope of Markovian embeddings of non-Markovian dynamics and highlights the relevance of generalized GKLS generators for the description and numerical simulation of general quantum systems.
\end{abstract}

\maketitle

\section{Introduction}
The Gorini-Kossakowski-Lindblad-Sudarshan (GKLS) master equation \cite{Gorini1976,Lindblad1976} is the cornerstone result of the theory of open quantum systems \cite{Breuer2002,Rivas2011,Vacchini2024}. Besides ensuring that the evolution of the open system 
is mathematically well defined -- being described by a one-parameter family of completely positive trace preserving maps --
it yields a remarkably compact description, in which all relevant information about the impact of the environment on the system dynamics is
encoded directly at the level of the system's Hilbert space.

The main limitation of the GKLS framework is that 
its microscopic derivation relies on the assumption of Markovian dynamics, that is, 
on neglecting the memory effects, typically because the time scale of the environmental evolution is much faster than the open-system relaxation time. Pictorially, this corresponds to a situation in which any information transferred from the open system to the environment
is irreversibly lost within the environment and cannot flow back to the open system, resulting in a unidirectional flow of information out of the latter. While this picture can be rigorously substantiated in several physically relevant regimes, 
including the weak coupling \cite{Davies1974}, 
singular coupling \cite{Gorini1976b} or low density \cite{Dumcke1985} limits, 
many physical systems fall outside these regimes, for instance because of intermediate or strong couplings, finite-size effects or structured environments. In such cases, memory effects become relevant and a GKLS master equation on the system alone is not expected to provide a faithful description of its evolution, and so more general approaches to deal with non-Markovian dynamics are needed \cite{Rivas2014,Breuer2016,deVega2017,Li2018,Chruscinski2022a}.

Among the various techniques developed in this context, the so-called 
\emph{Markovian embeddings} \cite{Budini2013,Campbell2018,Nurdin2023,Xu2026} 
provide a way of exploiting the GKLS framework also in the characterization of non-Markovian dynamics.
The basic idea is to enlarge the description of the open system by introducing additional degrees of freedom, chosen such that the dynamics of the resulting compound system is Markovian, even though the reduced dynamics obtained by tracing out the additional degrees of freedom is generally non-Markovian.
This idea is indeed not peculiar to quantum mechanics: analogous constructions exist in classical probability theory, where non-Markovian stochastic processes can be embedded into a larger state space in which the corresponding process becomes Markovian \cite{Bao2005,vanKampen2007,Siegle2010}. In particular, 
pioneered by Imamo{\u g}lu \cite{Imamogly1994} and developed by Garraway \cite{Garraway1997a,Garraway1997b} to describe non-perturbatively 
the decay of an atom in a cavity in the strong coupling regime, 
the pseudomode approach represents a powerful and versatile Markovian-embedding technique. Here, the original, unitary environment is replaced
by a network of modes -- the pseudomodes -- that are damped by a GKLS dissipator; compared to other embedding strategies, thus, the Lindblad operators act only on the additional degrees of freedom and not directly on the system of interest.
From a physical perspective, this means that the action of the environment is partitioned into two parts: a non-Markovian core,
which directly interacts with the open system via a Hamiltonian term and encloses all the memory effects of the dynamics, 
and a further residual component, which accounts for the unidirectional leak of information out of the non-Markovian core~\cite{Mazzola2009}.

Although the original results were rigorously proven \cite{Garraway1997a} under certain constraints, including an excitation-preserving system-environment interaction, subsequent equivalence theorems \cite{Tamascelli2018,Chen2019,Smirne2022} 
established the applicability of the pseudomode approach to all bosonic or fermionic Gaussian environments.
Whenever the one- and two-time correlators of the environmental interaction operators under their corresponding free dynamics are the same in,
respectively, the unitary environment and the pseudomode network, 
then also the reduced open-system dynamics in the two configurations will coincide. 
Due to Wick's theorem, the Gaussianity of the bath is, in fact, what guarantees that only one- and two-time correlators determine the reduced dynamics of the open system; the fact that such correlators lead to the same dynamics in the two configurations then essentially follows
from the possibility to dilate the GKLS master equation governing the open system plus pseudomode compound to a larger unitary dynamics.
Importantly, the equivalence between the unitary and the pseudomode configurations 
concerns not only the reduced states of the open system, but also the multi-time expectation values, 
thus providing a general tool to fully characterize open quantum systems in the non-Markovian regime.
The Markovian embedding via pseudomodes\footnote{Note that the pseudomodes are sometimes referred to as mesoscopic leads
in the literature on fermionic environments.}  
has in fact found numerous applications in several fields investigating non-Markovian quantum dynamics,
including quantum thermodynamics \cite{Brenes2020,Lacerda2023,Lacerda2024,Menczel2024,Albarelli2025,Kessing2026}, quantum metrology \cite{Das2026},
quantum simulation \cite{Lemmer2018,Li2024} and spectroscopy \cite{Medina2021,Nusseler2022,Ferracin2024}; 
remarkably, the pseudomode approach has been strictly linked to other strategies to non-Markovian dynamics \cite{Xu2026b,Muller2026}.

Recently, the pseudomode framework has been further extended along two directions: first, through the introduction of unphysical modes \cite{Lambert2019,Pleasance2020,Menczel2024}, which allows for a non-GKLS dissipator on the pseudomodes and 
non-Hermitian couplings between the system and the pseudomodes, with the aim of reducing
the number of the latter; second, by allowing for a dissipator acting directly on the system of interest, both in the original and in the corresponding pseudomode configuration \cite{Menczel2024}.
Relying on influence-functional techniques for both unitary and non-unitary Gaussian environments, 
it has been shown that the coincidence of one- and two-time correlators guarantees the same open-system dynamics even when
the global evolution of the pseudomode configuration is unphysical, being not completely positive and not even hermiticity preserving.

In this work, we recover in a unified way the results of \cite{Lambert2019,Pleasance2020,Menczel2024} using a fully algebraic derivation
that extends the proof of the equivalence theorem in \cite{Tamascelli2018} to include unphysical pseudomodes
as well as  GKLS dissipators acting on the system. 
Besides providing an alternative route to the generalized formulation of the pseudomode framework\footnote{While it is quite clear which of the two routes is shorter, we leave it to the reader's taste to decide which is simpler.}, our approach clarifies the mathematical structure of the generator governing the unphysical pseudomode dynamics, by tracing it back to the evolution of the dilated system. 
The relevant operators on the latter retain the same algebraic structure as those of physical pseudomodes, when evolved through the (possibly time-ordered) exponential of a non-Hermitian Hamiltonian and its \emph{inverse}, which, in turn, accounts for the appearance of the commutator with the non-Hermitian Hamiltonian in the generator of the system-pseudomode dynamics.

The remainder of the paper is organized as follows.
In Sect. \ref{sec:lemma}, we present the extended equivalence theorem, along with the Lemmas needed for its proof and a conceptual sketch of the latter; we formulate the theorem for two configurations
involving two generic Gaussian environments $E$ and $B$, a GKLS dissipator acting on the system $S$ and a non-GKLS dissipator acting on $B$.
In Sect. \ref{sec:rtp}, we detail how to get the explicit realization of a network of pseudomodes, 
and illustrate them with some simple examples.
Final remarks and possible outlooks are reported in Sect.~\ref{sec:con}.
The proofs of the Lemmas and of the Theorem are contained in the Appendices.

\section{The extended equivalence theorem} \label{sec:lemma}

\begin{theoremnon}
Consider a finite dimensional open quantum system $S$
with dimension $d_S$ and
a bosonic environment $E$, such that the evolution of their joint state $\rho^{{\scriptscriptstyle (\mathrm{I})}}_{SE}(t)$ is fixed by the master equation
\begin{equation}\label{eq:gkls1}
\frac{d}{dt} \rho^{{\scriptscriptstyle (\mathrm{I})}}_{SE}(t) = - i \left[\widehat{H}_{SE}(t), \rho^{{\scriptscriptstyle (\mathrm{I})}}_{SE}(t)\right] + \mathcal{D}_S(t)\otimes \mathcal{I}_E\left[\rho^{{\scriptscriptstyle (\mathrm{I})}}_{SE}(t)\right], 
\end{equation}
with the Hermitian system-environment Hamiltonian 
\begin{equation}\label{eq:hse}
\widehat{H}_{SE}(t) = \widehat{H}_S(t)\otimes \mathbbm{1}_E+\mathbbm{1}_S \otimes \widehat{H}_E  + \sum^{\kappa}_{r=1} \widehat{A}_{S, r}(t) \otimes \widehat{G}_{E,r},
\end{equation}
and the GKLS dissipator acting on the open system 
\begin{equation}\label{eq:dss}
\mathcal{D}_S(t)\left[\rho_S\right] = \sum_{j=1}^{m} \gamma_{S,j}(t) 
\left( \widehat{L}_{S,j}(t) \rho_S \widehat{L}^{\dagger}_{S,j}(t)
-\frac{1}{2} \left\{\widehat{L}^{\dagger}_{S,j}(t)\widehat{L}_{S,j}(t), \rho_S\right\}\right), 
\quad \gamma_{S,j}(t) \geq 0,
\end{equation}
with $m \leq d_S^2-1$;
assume moreover an initial factorized state
\begin{equation}\label{eq:rse0}
\rho^{{\scriptscriptstyle (\mathrm{I})}}_{SE}(0) = \rho_S(0) \otimes \rho_E(0),
\end{equation}
with a fixed environmental initial state $\rho_E(0)$.

Consider also the same quantum system $S$ interacting with a bosonic environment $B$, such that the evolution of $\rho^{{\scriptscriptstyle (\mathrm{II})}}_{SB}(t)$ is fixed by the equation
\begin{equation}\label{eq:gkls2}
\frac{d}{dt} \rho^{{\scriptscriptstyle (\mathrm{II})}}_{SB}(t) = - i \left[\widehat{H}_{SB}(t), \rho^{{\scriptscriptstyle (\mathrm{II})}}_{SB}(t)\right] + \mathcal{D}_S(t)\otimes \mathcal{I}_B\left[\rho^{{\scriptscriptstyle (\mathrm{II})}}_{SB}(t)\right] 
+ \mathcal{I}_S \otimes \mathcal{D}_B\left[\rho^{{\scriptscriptstyle (\mathrm{II})}}_{SB}(t)\right] , 
\end{equation}
with system-environment Hamiltonian
\begin{equation}\label{eq:hsb}
\widehat{H}_{SB}(t) = \widehat{H}_S(t)\otimes \mathbbm{1}_B + \mathbbm{1}_S\otimes \widehat{H}_B  + \sum^{\kappa}_{r=1} \widehat{A}_{S, r}(t) \otimes \widehat{F}_{B,r},
\end{equation}
which is not necessarily Hermitian, since one can have $\widehat{F}^{\dagger}_{B,r} \neq \widehat{F}_{B,r}$,
the same GKLS dissipator $\mathcal{D}_S(t)$ as in Eq.(\ref{eq:dss}) and the dissipator acting on $B$
\begin{eqnarray}
    \mathcal{D}_{B}[\rho_{B}] &=& 
    \sum_{i=1}^n \gamma_{B,i} \llrr{ \widehat{L}_{B,i} \rho_{B} \widehat{L}_{B,i}^\dagger
    -\frac{1}{2} \left \{ \widehat{L}_{B,i}^\dagger \widehat{L}_{B,i}, \rho_{B} \right \}}, 
    \quad \gamma_{B,i} \in \mathbb{C},\label{eq:dbb}
\end{eqnarray}
which is not necessarily of the GKLS form, since the coefficients $\gamma_{B,i}$ can be complex; 
assume moreover an initial factorized state
\begin{equation}\label{eq:rsb0}
\rho^{{\scriptscriptstyle (\mathrm{II})}}_{SB}(0) = \rho_S(0) \otimes \rho_B(0),
\end{equation}
with a fixed environmental initial state $\rho_B(0)$.

Consider the one- and two-time correlators of the environmental interaction operators 
under the corresponding free evolutions; namely,
\begin{equation}
G^{{\scriptscriptstyle (\mathrm{I})}}_{E,r}(t)=\Tr_E \left\{\widehat{G}_{E,r} e^{-i \widehat{H}_{E} t}\rho_{E}(0)e^{i \widehat{H}_{E} t}\right\},
\quad F^{{\scriptscriptstyle (\mathrm{II})}}_{B,r}(t)=\Tr_B \left\{\widehat{F}_{B,r} e^{\mathcal{L}_B t}\left[\rho_{B}(0)\right]\right\},\label{eq:1t}
\end{equation} 
where
\begin{equation}\label{eq:lb}
\mathcal{L}_B [\rho_B] = -i \left[\widehat{H}_B, \rho_B\right] + \mathcal{D}_B[\rho_B],
\end{equation}
and
\begin{eqnarray}
C^{{\scriptscriptstyle (\mathrm{I})}}_{r r'}(t+s,s) &=& \Tr_E\left \{\widehat{G}_{E,r}e^{-i \widehat{H}_{E} t} 
\widehat{G}_{E,r'} e^{-i \widehat{H}_{E} s} \rho_E(0)e^{i \widehat{H}_{E} s}e^{i \widehat{H}_{E} t}\right\}, \nonumber\\
 C_{r r'}^{{\scriptscriptstyle (\mathrm{II})}}(t+s,s) &=& \Tr_B \left\{\widehat{F}_{B,r}e^{\mathcal{L}_{B}t}\left[ \widehat{F}_{B,r'} e^{\mathcal{L}_B s}
 \left[ \rho_{B}(0)\right]
 \right]\right\}.  \label{eq:corru}
\end{eqnarray}

If the bosonic environments $E$ and $B$ are Gaussian in the sense that
\begin{enumerate}[label=\roman*)]
    \item   $\rho_E(0)$
and $\rho_B(0)$ are Gaussian states,
\item $\widehat{H}_E$ and $\widehat{H}_B$ 
are at most quadratic in the creation and annihilation operators,
\item $\widehat{G}_{E,r},$ $\widehat{F}_{B,r}$ and $\widehat{L}_{B,i}$ are at most linear in the creation and annihilation operators,
\end{enumerate}
then the following implication holds 
\begin{gather}
  \begin{aligned}
    G^{{\scriptscriptstyle (\mathrm{I})}}_{E,r}(t) &= F^{{\scriptscriptstyle (\mathrm{II})}}_{B,r}(t) \\
    C^{{\scriptscriptstyle (\mathrm{I})}}_{r r'}(t+s,s) &= C^{{\scriptscriptstyle (\mathrm{II})}}_{r r'}(t+s,s) \qquad \forall r, r' \, \forall t,s \geq 0
  \end{aligned} \nonumber \\[1ex]
  \Downarrow \nonumber \\[1ex]
  \rho^{{\scriptscriptstyle (\mathrm{I})}}_S(t) = \rho^{{\scriptscriptstyle (\mathrm{II})}}_S(t) \qquad \forall t \geq 0. \label{eq:impl}
\end{gather}
\end{theoremnon}

The Theorem compares two configurations. In the first, we have an open quantum system $S$, whose free evolution\footnote{Here we use the expression ''free evolution'' of $S$ to denote the evolution that one would have when only $S$ is present, without any $E$ or $B$ (and similarly for the free evolutions of $E$ and $B$); indeed, from a microscopic point of view such a ''free evolution'' 
might provide an effective description resulting from the interaction with some further degrees of freedom.} 
is fixed by a GKLS generator,  interacting with a bosonic environment $E$, whose free evolution is fixed by a Hamiltonian; 
in the second configuration, the same open quantum system $S$ interacts with a bosonic environment $B$, whose free evolution is fixed by a non-Hamiltonian generator.
Having the same open quantum system in the two configurations means that its free evolution is the same -- i.e., it is fixed by the same GKLS generator --
and that the $S$-interaction operators in, respectively, $\widehat{H}_{SE}(t)$ and $\widehat{H}_{SB}(t)$ are the same; 
note that this also means that the number of interaction operators in the two configurations is the same.
The statement of the Theorem is that, if the two bosonic environments are Gaussian, i.e., 
under the assumptions i)-iii)\footnote{Actually, as will be clear from the proof, the key point
is that one can apply the Wick's theorem to the multitime correlation functions of the environments, see the paragraphs after Eqs.(\ref{eq:cbjjj}) and (\ref{eq:c3j1}),
which is a weaker requirement than the assumptions i)-iii) and has been used as the general definition of Gaussian environments \cite{Efremov1981}; 
in any case, the assumptions i)-iii) provide the typical scenario of such Gaussian environments.}, the equality, in the two configurations, 
of the one- and two-time correlators of the environmental
interaction operators under their free evolutions guarantees that the reduced $S$ dynamics is also the same.

The open quantum system $S$ taken into account can be fully generic, for example being itself a multipartite system 
and including a driving term that corresponds to a time-dependent free
$S$ Hamiltonian; the $S$ interaction operators are also fully general, possibly including some time dependence that describes, for example, 
the turning on and off of the coupling of a working substance with the baths in a thermal machine \cite{Albarelli2025}.
Furthermore, as a relevant special case, if the initial environmental states are stationary with respect to the corresponding free dynamics 
and are such that the expectation values of the environmental interaction operators 
are zero, then the identity of reduced $S$ dynamics in the two configurations is guaranteed by the equality of the two-time correlators, which actually depend only on the time difference
of their argument: explicitly, Eq.(\ref{eq:impl}) can be replaced by
\begin{equation}
  C^{{\scriptscriptstyle (\mathrm{I})}}_{rr'}(t,0) = C^{{\scriptscriptstyle (\mathrm{II})}}_{rr'}(t,0) \quad \forall r, r', \: \forall t \geq 0 \quad \Longrightarrow \quad \rho^{{\scriptscriptstyle (\mathrm{I})}}_S(t) = \rho^{{\scriptscriptstyle (\mathrm{II})}}_S(t) \quad \forall t \geq 0.
  \label{eq:impl2}
\end{equation}
This is the typical situation occurring, for example, for initial thermal states
\begin{equation}\label{eq:thermeb}
\rho_{E}(0) = \frac{e^{- \beta_E \widehat{H}_E}}{\mbox{Tr}\left\{e^{- \beta_E \widehat{H}_E}\right\}}, \qquad 
\rho_{B}(0) = \frac{e^{- \beta_B \widehat{H}_B}}{\mbox{Tr}\left\{e^{- \beta_B \widehat{H}_B}\right\}};
\end{equation}
interestingly, the two (inverse) temperatures in Eq.(\ref{eq:thermeb}) can be different, that is, 
the condition in Eq.(\ref{eq:impl2}) can be satisfied even if $\beta_E \neq \beta_B$. In particular, 
a zero-temperature environment can be equivalent to a finite-temperature one, as known, for the case of unitary environments, 
within the context of the thermofield \cite{Diosi1998,Yu2004,Blasone2011,deVega2015}
or thermalized spectral density \cite{Tamascelli2019} formalisms.

As stated in the Introduction, the theorem above generalizes the equivalence theorem of \cite{Tamascelli2018} in two directions: i) including a time-dependent GKLS dissipator that acts directly on the open system 
and ii) allowing for a non-Hermitian coupling of the environment $B$ with the system, 
as well as for a non-GKLS dissipator on $B$. 
In particular, the presence of a possibly non-Hermitian Hamiltonian $\widehat{H}_{SB}(t)$
and of complex coefficients $\gamma_{B,i}$ in the dissipator $\mathcal{D}_B$ implies that the global $S\mbar B$ evolution will in general not be completely positive, and 
will actually
not even preserve the positivity, nor the Hermiticity of the time-evolved operator $\rho^{{\scriptscriptstyle (\mathrm{II})}}_{SB}(t)$. Despite that, the equality of the one- and two-time correlators 
with those of the $S\mbar E$ configuration guarantees
that the reduced open-system operator $\rho^{{\scriptscriptstyle (\mathrm{II})}}_S(t)$ is a well-defined state, evolving under a completely positive evolution.
From a mathematical perspective, the Theorem above can thus be seen as defining a class of non-completely-positive (nor positive, nor Hermiticity-preserving) maps on $S\mbar B$
that lead to reduced completely positive maps, after the partial trace on $B$. 
Indeed, enforcing $\gamma_{B,i} \geq 0$ and $\widehat{F}_{B,r} = \widehat{F}^{\dag}_{B,r}$ 
reestablishes the physicality of the environment $B$, while $\gamma_{S,j}(t) = 0$ corresponds to the case of a closed 
$S\mbar E$ compound; with the three conditions taken together, 
the result of \cite{Tamascelli2018} is recovered from the theorem above.\\
\begin{figure}[tp!]
 \includegraphics[clip,width=\columnwidth]{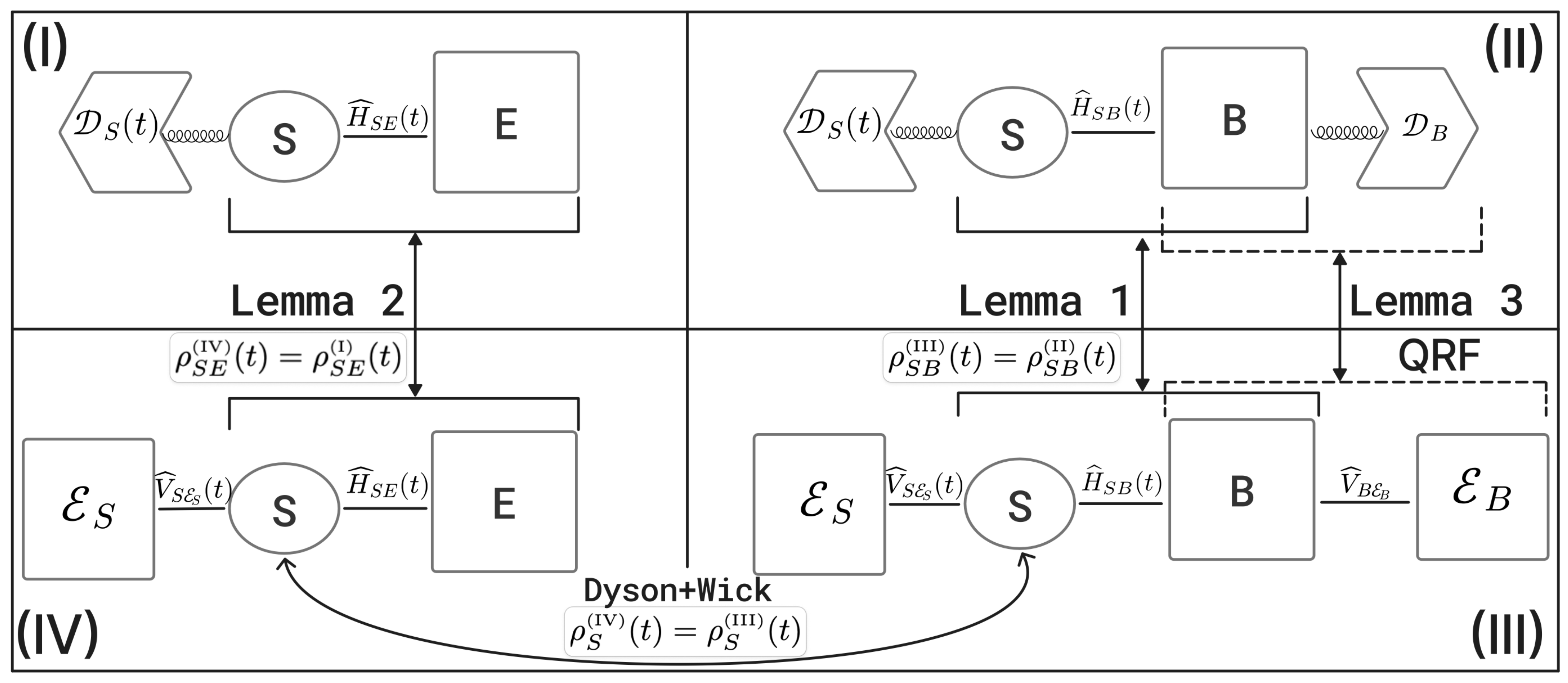}
	\caption{Conceptual sketch of the proof. The Theorem establishes the equivalence of the $S$-reduced dynamics in, respectively, configuration $(I)$ and configuration $(II)$. Configuration $(I)$ involves the open system $S$ and the Gaussian bosonic environment $E$, 
    with the evolution fixed by a Hermitian Hamiltonian $\widehat{H}_{SE}(t)$,
    along with a possibly time-dependent GKLS dissipator $\mathcal{D}_S(t)$ that acts on $S$; configuration $(II)$
    involves the same open system $S$ and the Gaussian bosonic environment $B$, with the evolution fixed by a possibly non-Hermitian Hamiltonian $\widehat{H}_{SB}(t)$,
    along with the GKLS dissipator $\mathcal{D}_S(t)$ and the possibly non-GKLS dissipator $\mathcal{D}_B$. Lemma \ref{lem:lem1}
    establishes the equivalence between the $S\mbar B$ dynamics in configuration $(II)$ and the $S\mbar B$-reduced dynamics
    in configuration $(III)$ that includes, besides $S$ and $B$, 
    two auxiliary zero-temperature bosonic environments $\mathcal{E}_S$ and $\mathcal{E}_B$; the former interacts with $S$ via the Hermitian possibly time-dependent term $\widehat{V}_{S{\mathcal{E}_{\!\scriptscriptstyle S}}}(t)$,
    while the latter interacts with $B$ with the possibly non-Hermitian term $\widehat{V}_{B{\mathcal{E}_{\!\scriptscriptstyle B}}}$.
    Lemma \ref{lem:lem3} establishes the equivalence between the $S\mbar E$ dynamics in configuration $(I)$ 
    and the $S\mbar E$- reduced dynamics in configuration $(IV)$, which includes $S, E$ and $\mathcal{E_S}$
    that interact unitarily via $\widehat{H}_{SE}(t)$ and $\widehat{V}_{S{\mathcal{E}_{\!\scriptscriptstyle S}}}(t)$. 
    Lemma \ref{lem:lem2} establishes the equivalence between the two-time correlators of the $B$-operators with respect to the free dynamics of $B$ in, respectively, configurations $(II)$ and $(III)$, as expressed by 
    the quantum regression formula (QRF)
    in Eq.(\ref{eq:l2})
    -- the dashed lines stress that the equivalence
    concerns environmental quantities in their free evolution, rather than the system dynamics
    in the presence of interactions; moreover, the corresponding equivalence
    between configurations $(I)$ and $(IV)$ holds trivially since the free environmental dynamics is the same by construction.
    The Dyson expansion and the Wick's theorem applied to the two global Hamiltonian configurations $(III)$ and $(IV)$ guarantee
    the equivalence of the $S$-reduced dynamics, provided that the respective one- and two-time environmental correlators are the same, thus connecting configurations $(I)$ and $(II)$ and proving the implication in Eq.(\ref{eq:impl}).} 
	\label{fig:fig}
\end{figure}	
The proof builds upon three lemmas and relies on the introduction of two auxiliary configurations -- a quadripartite and a tripartite one -- where the non-Hamiltonian generators are replaced by Hamiltonian ones
via the introduction of further bosonic environments.
In figure \ref{fig:fig}, we report the different configurations involved, 
along with a conceptual sketch of the proof.

\begin{lemma}\label{lem:lem1}
Consider a quadripartite configuration $S\mbar B\mbar {\mathcal{E}_{\!\scriptscriptstyle S}}\mbar {\mathcal{E}_{\!\scriptscriptstyle B}}$, where $S$ and $B$ are the same open system and environment of the configuration ${(\mathrm{II})}$ of the Theorem, while ${\mathcal{E}_{\!\scriptscriptstyle B}}$ and ${\mathcal{E}_{\!\scriptscriptstyle S}}$ are two further bosonic environments, with total (possibly non-Hermitian) Hamiltonian
\begin{align}\label{eq:hsbee}
\widehat{H}_{SB{\mathcal{E}_{\!\scriptscriptstyle S}}{\mathcal{E}_{\!\scriptscriptstyle B}}}(t) &= \widehat{H}_{SB}(t)+\widehat{H}_{{\mathcal{E}_{\!\scriptscriptstyle S}}}+\widehat{H}_{{\mathcal{E}_{\!\scriptscriptstyle B}}}  
+\widehat{V}_{S{\mathcal{E}_{\!\scriptscriptstyle S}}}(t)
+ \widehat{V}_{B{\mathcal{E}_{\!\scriptscriptstyle B}}}. 
\end{align}
Here, $\widehat{H}_{SB}(t)$ is the same system-environment Hamiltonian in Eq.(\ref{eq:hsb}), while
$\widehat{H}_{{\mathcal{E}_{\!\scriptscriptstyle S}}}$ and $\widehat{H}_{{\mathcal{E}_{\!\scriptscriptstyle B}}}$ are the two free Hamiltonians of the two further environments,
\begin{align}
\widehat{H}_{{\mathcal{E}_{\!\scriptscriptstyle S}}} &=  \sum^{m}_{j=1} \int_{-\infty}^{\infty} d \omega\,  \omega \,  
\widehat{b}^{\dag}_{{\mathcal{E}_{\!\scriptscriptstyle S}}}(\omega, j) \widehat{b}_{{\mathcal{E}_{\!\scriptscriptstyle S}}}(\omega, j), 
\nonumber\\
\label{eq:hhee}
\widehat{H}_{{\mathcal{E}_{\!\scriptscriptstyle B}}} &=  \sum^{n}_{i=1} \int_{-\infty}^{\infty} d \omega\,  \omega \,  
\widehat{b}^{\dag}_{{\mathcal{E}_{\!\scriptscriptstyle B}}}(\omega, i) \widehat{b}_{{\mathcal{E}_{\!\scriptscriptstyle B}}}(\omega, i), 
\end{align}
where $\widehat{b}_{{\mathcal{E}_{\!\scriptscriptstyle S}}}(\omega, j)$ and $\widehat{b}^{\dag}_{{\mathcal{E}_{\!\scriptscriptstyle S}}}(\omega, j)$ are bosonic
annihilation and creation operators of a Fock space $\mathcal{H}_{{\mathcal{E}_{\!\scriptscriptstyle S}},j}$,
\begin{equation}\label{eq:CCR}
\left[\widehat{b}_{{\mathcal{E}_{\!\scriptscriptstyle S}}}(\omega, j), \widehat{b}_{{\mathcal{E}_{\!\scriptscriptstyle S}}}(\varpi, j')\right] = 0, \quad
\left[\widehat{b}_{{\mathcal{E}_{\!\scriptscriptstyle S}}}(\omega, j), \widehat{b}^{\dag}_{{\mathcal{E}_{\!\scriptscriptstyle S}}}(\varpi, j')\right] = \delta_{j j'} \delta(\omega-\varpi),
\end{equation}
so that the Fock space associated with ${\mathcal{E}_{\!\scriptscriptstyle S}}$ is $\mathcal{H}_{{\mathcal{E}_{\!\scriptscriptstyle S}}}=\bigotimes_{j=1}^{m}\mathcal{H}_{{\mathcal{E}_{\!\scriptscriptstyle S}},j}$, 
and similarly for $\widehat{b}_{{\mathcal{E}_{\!\scriptscriptstyle B}}}(\omega, i)$ and $\widehat{b}^{\dag}_{{\mathcal{E}_{\!\scriptscriptstyle B}}}(\omega, i)$ and $\mathcal{H}_{{\mathcal{E}_{\!\scriptscriptstyle B}}}$;
in addition, $\widehat{V}_{S{\mathcal{E}_{\!\scriptscriptstyle S}}}(t)$ and $\widehat{V}_{B{\mathcal{E}_{\!\scriptscriptstyle B}}}$ are  system-environment and environment-environment interaction terms,
\begin{align}
\widehat{V}_{S{\mathcal{E}_{\!\scriptscriptstyle S}}}(t) &= i\sum^{m}_{j=1}  \sqrt{\frac{\gamma_{S,j}(t)}{2 \pi}}
\int_{-\infty}^{\infty}\hspace{-5pt} d \omega 
\left(\widehat{L}_{S,j}(t) \otimes\widehat{b}^{\dag}_{{\mathcal{E}_{\!\scriptscriptstyle S}}}(\omega, j) - \widehat{L}^{\dag}_{S,j}(t)
\otimes\widehat{b}_{{\mathcal{E}_{\!\scriptscriptstyle S}}}(\omega, j)\right), 
\nonumber\\
\widehat{V}_{B{\mathcal{E}_{\!\scriptscriptstyle B}}} &= i\sum^{n}_{i=1}
\sqrt{\frac{\gamma_{B,i}}{2 \pi}}
\int_{-\infty}^{\infty}\hspace{-5pt} d \omega \left(
\widehat{L}_{B,i} \otimes\widehat{b}^{\dag}_{{\mathcal{E}_{\!\scriptscriptstyle B}}}(\omega, i) - \widehat{L}^{\dag}_{B,i}
\otimes\widehat{b}_{{\mathcal{E}_{\!\scriptscriptstyle B}}}(\omega, i)\right).\label{eq:vvee}
\end{align}
Let $\widehat{Q}_{SB{\mathcal{E}_{\!\scriptscriptstyle S}}{\mathcal{E}_{\!\scriptscriptstyle B}}}(t)$ be the (possibly non-unitary) evolution operator
\begin{equation}\label{eq:qsbee}
\widehat{Q}_{SB{\mathcal{E}_{\!\scriptscriptstyle S}}{\mathcal{E}_{\!\scriptscriptstyle B}}}(t) = T_{\leftarrow} e^{-i\int_{0}^t d s\widehat{H}_{SB{\mathcal{E}_{\!\scriptscriptstyle S}}{\mathcal{E}_{\!\scriptscriptstyle B}}}(s)},
\end{equation}
with $T_{\leftarrow} $ the time-ordering operator, and $\rho^{{\scriptscriptstyle (\mathrm{III})}}_{SB{\mathcal{E}_{\!\scriptscriptstyle S}}{\mathcal{E}_{\!\scriptscriptstyle B}}}(t)$ the time-evolved global operator
\begin{equation}\label{eq:rho3t}
\rho^{{\scriptscriptstyle (\mathrm{III})}}_{SB{\mathcal{E}_{\!\scriptscriptstyle S}}{\mathcal{E}_{\!\scriptscriptstyle B}}}(t) = \widehat{Q}_{SB{\mathcal{E}_{\!\scriptscriptstyle S}}{\mathcal{E}_{\!\scriptscriptstyle B}}}(t) \rho^{{\scriptscriptstyle (\mathrm{III})}}_{SB{\mathcal{E}_{\!\scriptscriptstyle S}}{\mathcal{E}_{\!\scriptscriptstyle B}}}(0) \widehat{Q}^{-1}_{SB{\mathcal{E}_{\!\scriptscriptstyle S}}{\mathcal{E}_{\!\scriptscriptstyle B}}}(t); 
\end{equation}
the initial state is 
\begin{equation}
\rho^{{\scriptscriptstyle (\mathrm{III})}}_{SB{\mathcal{E}_{\!\scriptscriptstyle S}}{\mathcal{E}_{\!\scriptscriptstyle B}}}(0) =\rho^{{\scriptscriptstyle (\mathrm{III})}}_{SB}(0) \otimes
\ketbrasub{0}{0}{\mathcal{E}_{\!\scriptscriptstyle S}}
\otimes
\ketbrasub{0}{0}{\mathcal{E}_{\!\scriptscriptstyle B}}
,\label{eq:rho30}
\end{equation}
where $\ket{0}_{{\mathcal{E}_{\!\scriptscriptstyle S}}} = \bigotimes_{j=1}^{m} \ket{0_j}$, with $\widehat{b}_{{\mathcal{E}_{\!\scriptscriptstyle S}}}(\omega, j) \ket{0_j} = 0$ for any $\omega$, is the vacuum state of $\mathcal{H}_{{\mathcal{E}_{\!\scriptscriptstyle S}}}$, 
and $\ket{0}_{{\mathcal{E}_{\!\scriptscriptstyle B}}}$ the vacuum state of $\mathcal{H}_{{\mathcal{E}_{\!\scriptscriptstyle B}}}$.

Then, we have
\begin{equation}\label{eq:ug32}
\rho^{{\scriptscriptstyle (\mathrm{III})}}_{SB}(t) = \rho^{{\scriptscriptstyle (\mathrm{II})}}_{SB}(t),
\end{equation}
where $\rho^{{\scriptscriptstyle (\mathrm{II})}}_{SB}(t)$ is the solution of Eq.(\ref{eq:gkls2}), with the (now not necessarily factorized) initial condition $\rho^{{\scriptscriptstyle (\mathrm{II})}}_{SB}(0) = \rho^{{\scriptscriptstyle (\mathrm{III})}}_{SB}(0) $.
\end{lemma}

This Lemma establishes a dilation of the master equation of the $S\mbar B$ configuration ${(\mathrm{II})}$ of the Theorem, that is, an evolution generated by a (in our case possibly non-Hermitian) Hamiltonian on an extended system, such that the master equation coincides \emph{exactly} with the reduced dynamics obtained after tracing out the added degrees of freedom. As for the dilations of standard GKLS master equations \cite{Gardiner2004}, the crucial point is that the couplings distribution is flat, i.e., it does not depend on the frequency of the auxiliary environment -- see Eq.(\ref{eq:vvee}). 
From a mathematical perspective, this leads to a lower unbounded Hamiltonian \cite{Burgarth2017,Nakabayashi2026}, 
which requires some care; 
in particular, quantum stochastic calculus \cite{Hudson1984,Parthasarathy1992,Barchielli2013} 
allows for a fully rigorous treatment.
We note that the initial state of the auxiliary environments can be taken as the vacuum state, see Eq.(\ref{eq:rho30}), 
irrespectively of the initial states of the environment $B$; in other terms, not only one can extend to the auxiliary environments ${\mathcal{E}_{\!\scriptscriptstyle S}}$ and ${\mathcal{E}_{\!\scriptscriptstyle B}}$ 
the considerations made after Eq.(\ref{eq:thermeb}), 
but one can choose for them a zero-temperature state even when $B$ is initially in a (Gaussian) non-thermal state. 

Lemma \ref{lem:lem1} generalizes Lemma 1 of \cite{Tamascelli2018} in two respects. First, we have now two auxiliary environments ${\mathcal{E}_{\!\scriptscriptstyle S}}$ and ${\mathcal{E}_{\!\scriptscriptstyle B}}$ 
since in the $S\mbar B$ configuration of the Theorem we have two dissipators, one for the open system $S$
and one for the bosonic environment $B$: each of the two
needs its own dilation, thus resulting in the overall quadripartite configuration. 
We note that the dissipator acting on $S$ includes (positive) time-dependent coefficients,
along with time-dependent operators, which however 
does not preclude the possibility to have a dilation of the dynamics with the help of a flat environment -- see also \cite{Amato2019}.  
Second, now the evolution after the dilation is not necessarily unitary, since the global Hamiltonian $\widehat{H}_{SB{\mathcal{E}_{\!\scriptscriptstyle S}}{\mathcal{E}_{\!\scriptscriptstyle B}}}(t)$ might be non-Hermitian,
as a result of the non-Hermiticity of both $\widehat{H}_{SB}(t)$
and $\widehat{V}_{B{\mathcal{E}_{\!\scriptscriptstyle B}}}$, the latter in turn due to the fact that the coefficients $\gamma_{B,i}$ of the dissipator on $B$ can be complex.
As a result, in general, the global evolution fixed by Eq.(\ref{eq:rho3t}) will not preserve the positivity and actually not even the Hermiticity of the global state 
(while the trace is preserved).
On the other hand, the combined use of  $\widehat{Q}_{SB{\mathcal{E}_{\!\scriptscriptstyle S}}{\mathcal{E}_{\!\scriptscriptstyle B}}}(t)$ and its inverse guarantees, via relations such as Eqs.(\ref{eq:dual2}) and (\ref{eq:key1}),
that the algebraic structure of the involved operators behaves as in a standard dilation, so that the reduced $S\mbar B$ dynamics is recovered exactly from the extended evolution.

We stress that the use of the \emph{inverse} $\widehat{Q}^{-1}_{SB{\mathcal{E}_{\!\scriptscriptstyle S}}{\mathcal{E}_{\!\scriptscriptstyle B}}}(t)$ differentiates the dilation introduced here 
from non-unitary dynamics that are typically used in the context of non-Hermitian physics \cite{Kawabata2019,Roccati2022}, where the evolution operator generated by 
a non-Hermitian Hamiltonian is considered in combination with its adjoint. 
The use of the inverse corresponds to the appearance of the commutator 
$\widehat{H}_{SB}(t) \rho^{{\scriptscriptstyle (\mathrm{II})}}_{SB}(t) - \rho^{{\scriptscriptstyle (\mathrm{II})}}_{SB}(t) \widehat{H}_{SB}(t)$ in Eq.(\ref{eq:gkls2}), without the adjoint on any of the two Hamiltonian terms, 
differently from the typical expression in non-Hermitian physics.

\begin{lemma}\label{lem:lem3}
Consider the tripartite configuration $S\mbar E\mbar {\mathcal{E}_{\!\scriptscriptstyle S}}$ with $S$ and $E$ the two parts of the original configuration $(I)$, and ${\mathcal{E}_{\!\scriptscriptstyle S}}$ the part of the configuration ${(\mathrm{III})}$,
with total state $\rho^{{\scriptscriptstyle (\mathrm{IV})}}_{SE{\mathcal{E}_{\!\scriptscriptstyle S}}}(t)$ evolving via
\begin{equation}
\frac{d}{dt} \rho^{{\scriptscriptstyle (\mathrm{IV})}}_{SE{\mathcal{E}_{\!\scriptscriptstyle S}}}(t) = - i \left[\widehat{H}_{SE{\mathcal{E}_{\!\scriptscriptstyle S}}}(t), \rho^{{\scriptscriptstyle (\mathrm{IV})}}_{SE{\mathcal{E}_{\!\scriptscriptstyle S}}}(t)\right],
\end{equation}
fixed by the Hermitian Hamiltonian
\begin{equation}
\widehat{H}_{SE{\mathcal{E}_{\!\scriptscriptstyle S}}}(t) = \widehat{H}_{SE}(t) + \widehat{H}_{{\mathcal{E}_{\!\scriptscriptstyle S}}} + \widehat{V}_{S{\mathcal{E}_{\!\scriptscriptstyle S}}}(t),
\end{equation}
with $\widehat{H}_{{\mathcal{E}_{\!\scriptscriptstyle S}}}$ and $\widehat{V}_{S{\mathcal{E}_{\!\scriptscriptstyle S}}}(t)$ as in Eqs.(\ref{eq:hhee}) and (\ref{eq:vvee}),
and with initial condition
\begin{equation}\label{eq:rho40}
\rho^{{\scriptscriptstyle (\mathrm{IV})}}_{SE{\mathcal{E}_{\!\scriptscriptstyle S}}}(0) = \rho^{{\scriptscriptstyle (\mathrm{I})}}_{SE}(0) \otimes  \ketbrasub{0}{0}{\mathcal{E}_{\!\scriptscriptstyle S}};
\end{equation}
then
\begin{equation}\label{eq:rho4t}
\rho^{{\scriptscriptstyle (\mathrm{IV})}}_{SE}(t) = \rho^{{\scriptscriptstyle (\mathrm{I})}}_{SE}(t),
\end{equation}
where $\rho^{{\scriptscriptstyle (\mathrm{I})}}_{SE}(t)$ is the solution of Eq.(\ref{eq:gkls1}), now with a generic initial condition $\rho^{{\scriptscriptstyle (\mathrm{I})}}_{SE}(0)$.
\end{lemma}

This Lemma establishes a dilation of the S-E configuration (I) of the Theorem, tracing back its  master equation
to the exact result obtained by taking the partial trace over the auxiliary environment $\mathcal{E}_{\!\scriptscriptstyle S}$
of an overall evolution  on the $S\mbar E\mbar {\mathcal{E}_{\!\scriptscriptstyle S}}$ configuration.
Since the original master equation is of the GKLS form, the global evolution in this case is unitary.

\begin{lemma}\label{lem:lem2}
Consider the bipartite system $B\mbar {\mathcal{E}_{\!\scriptscriptstyle B}}$ with $B$ and ${\mathcal{E}_{\!\scriptscriptstyle B}}$  the two parts of the quadripartite configuration ${(\mathrm{III})}$, the (possibly non-Hermitian) Hamiltonian
$\widehat{H}_{B{\mathcal{E}_{\!\scriptscriptstyle B}}}$ and the corresponding (possibly non-unitary) evolution operator $\widehat{Q}_{B{\mathcal{E}_{\!\scriptscriptstyle B}}}(t)$, explicitly
\begin{equation}\label{eq:bet}
\widehat{H}_{B{\mathcal{E}_{\!\scriptscriptstyle B}}} = \widehat{H}_{B} + \widehat{H}_{{\mathcal{E}_{\!\scriptscriptstyle B}}} + \widehat{V}_{B{\mathcal{E}_{\!\scriptscriptstyle B}}}, 
\quad \widehat{Q}_{B{\mathcal{E}_{\!\scriptscriptstyle B}}}(t) = e^{-i \widehat{H}_{B{\mathcal{E}_{\!\scriptscriptstyle B}}} t}.
\end{equation}
For any couple of $B$ operators $\widehat{X}_B$ and $\widehat{Y}_B$ we have
\begin{eqnarray}
&&\Tr_{B {\mathcal{E}_{\!\scriptscriptstyle B}}} \left\{\widehat{X}_{B}\widehat{Q}_{B{\mathcal{E}_{\!\scriptscriptstyle B}}}(t) \widehat{Y}_{B} \widehat{Q}_{B{\mathcal{E}_{\!\scriptscriptstyle B}}}(s)
\left(\rho_B(0)\otimes
\ketbrasub{0}{0}{\mathcal{E}_{\!\scriptscriptstyle B}}\right)\widehat{Q}^{-1}_{B{\mathcal{E}_{\!\scriptscriptstyle B}}}(s) 
\widehat{Q}^{-1}_{B{\mathcal{E}_{\!\scriptscriptstyle B}}}(t)\right\} \nonumber\\
&&
= \Tr_B \left\{\widehat{X}_{B}e^{\mathcal{L}_{B}t}\left[ \widehat{Y}_{B} e^{\mathcal{L}_B s}\left[
\rho_{B}(0)\right]\right]\right\},
\label{eq:l2}
\end{eqnarray}
where $\mathcal{L}_{B}$ is the generator defined in Eq.(\ref{eq:lb}).

\end{lemma}

This Lemma establishes the validity of the 
quantum regression formula for the two-time correlators of any couple of observables associated with $B$ 
\cite{Lax1968,Carmichael1993,Breuer2002,Gardiner2004,Guarnieri2014,Li2018,Vacchini2024}:
the two-time correlators defined with respect to the global $B \mbar {\mathcal{E}_{\!\scriptscriptstyle B}}$ dynamics fixed by the (possibly non-Hermitian) Hamiltonian $\widehat{H}_{B{\mathcal{E}_{\!\scriptscriptstyle B}}}$ 
are identical to those obtained via the corresponding reduced dynamics, that is, the one fixed by the local generator $\mathcal{L}_B$
-- see Lemma \ref{lem:lem1} for the case of trivial system $S$ and auxiliary environment ${\mathcal{E}_{\!\scriptscriptstyle S}}$, 
i.e., $\widehat{H}_S(t) = \widehat{A}_{S,r}(t)=\widehat{L}_{S,j}(t) = \widehat{H}_{{\mathcal{E}_{\!\scriptscriptstyle S}}} = \widehat{0}$.
Also in this case, it is the flat nature of the $B \mbar {\mathcal{E}_{\!\scriptscriptstyle B}}$ coupling, see Eq.(\ref{eq:vvee}), 
that guarantees the \emph{exact} validity of the quantum regression formula \cite{Lonigro2022,Lonigro2022b}. \\

Now the Theorem follows from the fact that, given a system-environment evolution fixed by a Hamiltonian, being it Hermitian or non-Hermitian, the reduced dynamics of the 
system is fixed by its free Hamiltonian, its interaction operators and the time-ordered multitime environmental correlators, 
which, thanks to the Gaussianity of the environment, can be expressed in terms of the one- and two-time correlators. 
The previous Lemmas allow us to link the comparison between the Hamiltonian configurations ${(\mathrm{III})}$ and ${(\mathrm{IV})}$
with the non-Hamiltonian configurations ${(\mathrm{II})}$ and ${(\mathrm{I})}$, which are the object of the Theorem.

\section{Realization of pseudomode networks}\label{sec:rtp}
The equivalence theorem presented in the previous section applies, in full generality, to two Gaussian bosonic environments, $E$ and $B$, interacting with the same 
open system $S$. Its primary application, however, is to situations in which the environment $E$, typically consisting of a continuum of modes, is replaced 
by a simpler environment $B$, made up of a finite, possibly small, number of damped modes; 
it is in this context that such damped modes are commonly referred to as \emph{pseudomodes}.
Additionally, in typical situations of interest, one can consider the environmental correlators 
$C^{{\scriptscriptstyle (\mathrm{I})}}_{rr'}(t,0)$\footnote{In this section, we will
restrict the analysis to the case of an initial stationary state of the environment, with vanishing expectation values of the interaction operators,
see Eq.(\ref{eq:impl2}) and the related discussion; for an explicit 
treatment of pseudomodes referred to nonstationary Gaussian baths, see~ \cite{Sukharnikov2026}.} of $E$ 
as given, because of some a-priori modeling or even of some experimental inputs.
The equivalence theorem ensures that the dynamics of the open system does not change if the original environment $E$ is replaced by 
a network of pseudomodes $B$ with the same correlators, 
\begin{equation}\label{eq:ccc}
C^{{\scriptscriptstyle (\mathrm{II})}}_{rr'}(t,0) = C^{{\scriptscriptstyle (\mathrm{I})}}_{rr'}(t,0),
\end{equation}
but it is not constructive, i.e.,
it does not provide a way to define the parameters of the network so that the equality is guaranteed.
In this section, we illustrate how to realize the pseudomode network, along with some simple representative examples.

\subsection{Transition to surrogate oscillators}
A systematic procedure, named transition to surrogate oscillators, to realize the network of physical pseudomodes has been developed in \cite{Mascherpa2020}; we will recall its main steps here, by including the possibility of having unphysical pseudomodes.

The basic observation is that the semigroup, possibly non-GKLS, free dynamics of the pseudomodes generated by $\mathcal{L}_B$ in Eq.(\ref{eq:lb})
leads to correlators $C^{{\scriptscriptstyle (\mathrm{II})}}_{rr'}(t,0)$ as in the second equation in Eq.(\ref{eq:corru}) that can be written as linear combinations of exponentials, irrespectively of the parameters fixing the specific network. To see this, consider $N$ pseudomodes, with $\widehat{b}_k$ and $\widehat{b}^{\dagger}_k$ the annihilation and creation operators
of the $k$-th pseudomode, and let $\widehat{{\bf B}}$ be the column vector of operators 
\begin{equation}
\widehat{{\bf B}} = \left(\widehat{b}_1, \ldots, \widehat{b}_N,\widehat{b}^{\dagger}_1, \ldots, \widehat{b}^{\dagger}_N\right)^{\top}.
\end{equation}
The most general quadratic\footnote{To simplify the discussion, we do not consider possible linear terms in the Hamiltonian
and constant terms in the Lindblad operators; for the solution of a GKLS equation that includes them, see~\cite{Nicacio2016}.} Hamiltonian $\widehat{H}_B$ can be written as
\begin{equation}\label{eq:hhb}
 \widehat{H}_B = \frac{1}{2}\widehat{{\bf B}}^{\dagger} H_B \widehat{{\bf B}},
\qquad  H_B= \begin{pmatrix}
W & G\\
G^* & W^{\top}
\end{pmatrix},
\end{equation}
where $H_B$ is the $2N \times 2N$ matrix of coefficients describing the pseuodomode individual energies 
and couplings among each other; indeed, $^*$ denotes element-wise complex conjugation, while $^{\top}$ 
transposition and $W = W^\dag, G = G^{\top}$ because of the hermiticity of $\widehat{H}_B$. 
Furthermore, let ${\bf L}_i \in \mathbb{C}^{2N}$ be the vector of coefficients
that expresses the Lindblad operator $\widehat{L}_{B,i}$ in Eq.(\ref{eq:dbb})
as a linear combination of creation and annihilation operators, according to
\begin{equation}\label{eq:ltopi}
    \widehat{L}_{B,i} = {\bf L}^{\top}_i \widehat{{\bf B}}.
\end{equation}
The expectation values of the creation and annihilation operators under the pseudomode free dynamics generated by $\mathcal{L}_B$ then satisfy the system of equations
\begin{equation}\label{eq:bmb}
    \frac{d}{d t} \langle \widehat{{\bf B}}(t) \rangle  = M \langle \widehat{{\bf B}}(t) \rangle, 
\end{equation}
with $\langle \widehat{b}_k(t) \rangle  = \Tr_B \left\{\widehat{b}_k e^{\mathcal{L}_{B}t}\left[ \rho_{B}(0) \right]\right\}$, 
and where $M$ is the $2N \times 2N$ matrix
\begin{equation}\label{eq:mm}
 M = - i
\Theta H_B  -\frac{1}{2}\Theta\sum_{i=1}^n \gamma_{B,i} 
{\bf L}^{*}_i{\bf L}^{\top}_i
+\frac{1}{2}\Theta\Xi\sum_{i=1}^n \gamma_{B,i} {\bf L}_i({\bf L}_i^*)^{\top} \Xi, 
\end{equation}
with ${\bf v} {\bf w}^{\top}$ the outer product of the vectors ${\bf v}$ and ${\bf w}$ 
and (denoting as $\mathbbm{1}_N$ the $N \times N$ identity matrix)
$$
\Theta = \begin{pmatrix}
\mathbbm{1}_N & 0\\
0 & -\mathbbm{1}_N
\end{pmatrix}, \quad \Xi = \begin{pmatrix}
0 & \mathbbm{1}_N \\
\mathbbm{1}_N  & 0
\end{pmatrix}.
$$
The solution of this system of equations can be written as 
$\langle \widehat{{\bf B}}(t) \rangle = e^{M t} \langle \widehat{{\bf B}}(0) \rangle$ and, crucially, 
also the corresponding two-time correlators can be written as
\begin{equation}\label{eq:bb0}
\langle \widehat{{\bf B}}(t) \widehat{b}_{k'}(0) \rangle =  e^{M t} \langle \widehat{{\bf B}}(0) \widehat{b}_{k'}(0) \rangle, 
\end{equation}
where $\langle \widehat{b}_k(t) \widehat{b}_{k'}(0) \rangle  = \Tr_B \left\{\widehat{b}_k e^{\mathcal{L}_{B}t}\left[ \widehat{b}_{k'} 
\rho_{B}(0)
 \right]\right\}$:
this is, in essence, what defines the quantum regression formula \cite{Lax1968}, 
which holds exactly by construction for the quantities defined as in the second equation in (\ref{eq:corru}) --
see the remark after Lemma \ref{lem:lem2}.

To simplify the discussion, let us now restrict to the case
where the system-environment interaction has only one term, i.e. $\kappa = 1$, so that we have only one environmental correlator
referred to the interaction operator, see Eq.(\ref{eq:hsb}),
\begin{equation}
\widehat{F}_B =  {\bf F}^{\top} \widehat{{\bf B}};
\end{equation}
we do not set any constraint between the first and last $N$ elements of the vector of coupling coefficients ${\bf F}$, since we allow for
$\widehat{F}^{\dagger}_B \neq \widehat{F}_B$, as we are including unphysical pseudomodes.
Because of Eq.(\ref{eq:bb0}), the pseudomode interaction-operator correlator can be written as
\begin{equation}\label{eq:aux1}
     C^{{\scriptscriptstyle (\mathrm{II})}}(t,0) =  {\bf F}^{\top} e^{M t} \langle \widehat{{\bf B}}(0) {\bf F}^{\top}\widehat{{\bf B}}(0)  \rangle,
\end{equation}
but then, assuming that the matrix $M$ can be diagonalized\footnote{In the case of a non-diagonalizable $M$, 
which is explicitly treated in \cite{Alford2026},
the decomposition of the correlator can be enriched by terms of the form 
$t^a e^{-\lambda t}$ for integer powers $a$.}, we get
\begin{equation}\label{eq:cwl}
    C^{{\scriptscriptstyle (\mathrm{II})}}(t,0) = \sum_{l=1}^{2N} w_l e^{\lambda_{l}t},
\end{equation}
where the $\lambda_l$s 
are the eigenvalues of $M$ and the $w_l$s are obtained from the left and right eigenvectors of $M$,
along with the coupling coefficients in ${\bf F}$ \cite{Mascherpa2020}.

Thus, irrespective of the specific network of pseudomodes, its correlator is necessarily a linear combination of exponentials
(provided that $M$ is diagonalizable). 
Accordingly, starting from the assigned correlator $C^{{\scriptscriptstyle (\mathrm{I})}}(t,0)$ of the unitary environment, 
the first step of the transition to surrogate oscillators is to seek an exponential decomposition of the form Eq.(\ref{eq:cwl}). The next step is to invert the construction described above, namely, to determine the pseudomode parameters, encoded in the matrix $M$ and the vector ${\bf F}$, that reproduce the prescribed coefficients $w_l$ and exponents $\lambda_l$. 
This inversion constitutes the most delicate part of the transition to surrogate oscillators developed in \cite{Mascherpa2020}, and we refer to that work for further details. 

Importantly, for a generic correlator $C^{{\scriptscriptstyle (\mathrm{I})}}(t,0)$, both its exponential decomposition and the subsequent inversion procedure are approximate, so that Eq.~(\ref{eq:ccc}) is generally satisfied only up to a finite error.
From a mathematical point of view, this limitation ultimately originates from an intrinsic difference in the analytic properties of the correlators associated with unitary and GKLS environments, which is particularly transparent in the frequency domain, that is, taking into account the spectral function\footnote{Note that
there is a factor 2 of difference with respect to the definition used, for example, in \cite{Mascherpa2020}.}
\begin{equation}\label{eq:spec}
    \mathcal{S}^{{\scriptscriptstyle (j)}}(\omega) =\mathfrak{R}{\left[\int_{0}^{\infty}C^{{\scriptscriptstyle (j)}}(t,0)e^{i \omega t} d t\right]}
    \quad j = \mathrm{I}, \mathrm{II}.
\end{equation}
In fact, while $\mathcal{S}^{{\scriptscriptstyle (\rm II)}}(\omega)$ is analytic in a neighborhood of zero frequency, 
this is not the case for $\mathcal{S}^{{\scriptscriptstyle (\rm I)}}(\omega)$  \cite{Mascherpa2020};
thinking for example to a zero-temperature bath, here one even has that $\mathcal{S}^{{\scriptscriptstyle (\rm I)}}(\omega)$ vanishes for negative frequencies, 
while it is nonzero for positive frequencies.
From a physical point of view, this reflects the fact that evaluating the environmental correlator through the GKLS generator 
can lead to deviations from properties — such as the fluctuation–dissipation relation and the detailed-balance condition —that characterize a unitarily evolving environment initially in a thermal state \cite{Talkner1986,Ford1996}.
From a practical perspective, however, the resulting mismatch can be regarded as one among the different sources of error affecting the pseudomode description of the dynamics, alongside, for instance, the errors involved in the numerical simulation of the system-pseudomode 
configuration whenever an analytical solution is not available. Moreover, its impact can be kept under control by means of suitable bounds 
relating the error in the reduced system dynamics 
to the difference between the environmental correlators \cite{Mascherpa2017,Huang2025}, or by assessing numerical 
convergence upon increasing the number of pseudomodes. 
Importantly, rigorous results provide convergence guarantees for such approximations, establishing polynomial decay of the error with the number of pseudomodes \cite{Trivedi2021} and polylogarithmic scaling of the latter with simulation time and inverse precision \cite{Thoenniss2025,Huang2026}.

Finally, we note that alternative fitting procedures targeting $\mathcal{S}^{{\scriptscriptstyle (\rm I)}}(\omega)$ have also been devised, 
which can be advantageous, for instance, to control more directly the behavior around zero frequency \cite{Medina2021,Lednev2024,Zhou2024}.

\subsection{Physical and unphysical thermal pseudomodes}
We are now ready to work out some simple examples. 
We focus on pseudomode generators $\mathcal{L}_B$ in Eq.(\ref{eq:lb}) fixed by the excitation-preserving Hamiltonian
\begin{equation}\label{eq:hbhb}
\widehat{H}_{B} = 
\sum_{k=1}^{N} \omega_{k} \widehat{b}^\dag_{k}\widehat{b}_{k} 
+ \sum_{j<k=1}^{N} \left(g_{j,k} \widehat{b}^\dag_{j}\widehat{b}_{k}+ g^*_{j,k} \widehat{b}_{j}\widehat{b}^\dag_{k}\right),
\end{equation}
where $\omega_k$ denotes the frequency of the $k$-th pseudomode and $g_{j,k}$ the coupling between the $j$-th and $k$-th pseudomodes, 
and by the local dissipator
\begin{align}
\mathcal{D}_{B}[\rho_{B}] =& \sum_{k=1}^N \Gamma_{k}(1+\bar{n}_{k})\left(\widehat{b}_{k} \rho_{B} \widehat{b}^\dag_{k}
-\frac{1}{2}\left\{\widehat{b}^\dag_{k}\widehat{b}_{k}, \rho_{B}\right\}\right)\nonumber\\
&+\Gamma_{k} \bar{n}_{k}\left(\widehat{b}^\dag_{k} \rho_{B} \widehat{b}_{k}
-\frac{1}{2}\left\{\widehat{b}_{k}\widehat{b}^\dag_{k}, \rho_{B}\right\}\right),\label{eq:dissp}
\end{align}
where (using units such that $k_B = 1$ so that $\beta=T^{-1}$)
\begin{equation}\label{eq:njk}
\bar{n}_{k} = \frac{1}{e^{\omega_{k}/T_{k}} -1}
\end{equation}
is the thermal occupation number of the pseudomode at frequency $\omega_{k}$, given its temperature $T_{k}$;
the coefficients $\Gamma_k$ can be complex numbers -- compare with Eq.(\ref{eq:dbb}) -- which, 
along with the non-Hermiticity of $\widehat{F}_B$, corresponds to the possible presence of unphysical pseudomodes.
This dissipator corresponds to, see Eqs.(\ref{eq:dbb}) and (\ref{eq:ltopi}),   
\begin{equation}\label{eq:cases}
    \gamma_{B,i} = \begin{cases}
    \Gamma_{i}(1+\bar{n}_{i}) & \quad i=1,\ldots N,  \\
    \Gamma_{i-N}\bar{n}_{i-N}   & \quad i=N+1, \ldots,2N
\end{cases} , \quad \left({\bf L}_i\right)_j = \delta_{i,j},
\end{equation}
where we denote as $({\bf v})_j$ the $j$-th element of the vector ${\bf v}$.
Furthermore, the initial pseudomode state is taken to be the thermal state
\begin{equation}\label{eq:rhob0}
\rho_B(0) = \bigotimes_{k=1}^{N}  \rho_{k}, \qquad \rho_{k} = \frac{e^{-\omega_k\widehat{b}^{\dag}_k\widehat{b}_k/T_{k}}}
{\Tr\left\{e^{-\omega_k\widehat{b}^{\dag}_k\widehat{b}_k/T_{k}}\right\}}.
\end{equation}

The simplest scenario is provided by the case of uncoupled pseudomodes, i.e., by a diagonal $H_B$ in Eq.(\ref{eq:hhb})
\begin{equation}
    H_B = \begin{pmatrix}
\Omega & 0\\
0 & \Omega
\end{pmatrix}, \qquad \Omega = \mbox{diag}\left(\omega_1,\ldots,\omega_N\right),
\end{equation}
which together with Eq.(\ref{eq:cases}) leads to, see Eq.(\ref{eq:mm}), 
\begin{equation}
    M = \mbox{diag}\left(- i \omega_1 - \frac{\Gamma_1}{2},\ldots,-i\omega_N - \frac{\Gamma_N}{2}, i \omega_1- \frac{\Gamma_1}{2},\ldots,i\omega_N- \frac{\Gamma_N}{2}\right).
\end{equation}
Since the matrix $M$ is diagonal, the correlator in Eq.(\ref{eq:cwl}) is readily obtained from Eq.(\ref{eq:aux1}), with
\begin{equation}\label{eq:eig1}
    \lambda_{l} = \begin{cases}
   - i \omega_l - \frac{\Gamma_l}{2} & \quad l=1,\ldots N,  \\
     i \omega_{l-N} - \frac{\Gamma_{l-N}}{2}  & \quad l=N+1, \ldots,2N
\end{cases} 
\end{equation}
and
\begin{equation}\label{eq:eigv1}
    w_{l} = \begin{cases}
    \left({\bf F}\right)_l \left({\bf F}\right)_{N+l} (1+\bar{n}_l) & \quad l=1,\ldots N,  \\
     \left({\bf F}\right)_{l-N} \left({\bf F}\right)_{l} \bar{n}_{l-N} & \quad l=N+1, \ldots,2N
\end{cases} ,
\end{equation}
where we used that for a thermal state
\begin{equation}
    \langle (\widehat{\bf B})_l (\widehat{\bf B})_{l'} \rangle = \delta_{l+N, l'} (1+\bar{n}_l) + \delta_{l-N,l'} \bar{n}_{l'}, \quad l, l'=1,\ldots 2N;\label{eq:bkbl}
\end{equation}
indeed, the initial condition in Eq.(\ref{eq:rhob0}) ensures stationarity, i.e., $\mathcal{L}_B[\rho_B(0)] = 0$
and hence $C^{{\scriptscriptstyle (\mathrm{II})}}(t+s,s) = C^{{\scriptscriptstyle (\mathrm{II})}}(t,0)$.

In the case of physical pseudomodes, $\widehat{F}_B^{\dagger} = \widehat{F}_B$ implies that 
$\left({\bf F}\right)^*_{N+l} = \left({\bf F}\right)_{l}$: that is, the coefficients $w_l$ 
providing the convex combination in Eq.(\ref{eq:cwl}) must be positive numbers, and one gets
\begin{align}
    C^{{\scriptscriptstyle (\mathrm{II})}}(t,0) &=
    \sum_{k=1}^{N}  \left|\left({\bf F}\right)_k\right|^2 
    \left((1+\bar{n}_k)e^{\left(-i \omega_k -\frac{\Gamma_k}{2}\right)t}+\bar{n}_ke^{\left(i \omega_k -\frac{\Gamma_k}{2}\right)t}\right)
    \nonumber\\
    &=\sum_{k=1}^{N}  \left|\left({\bf F}\right)_k\right|^2 e^{-\frac{\Gamma_k}{2} t}
    \left(\coth\left(\frac{\omega_k}{2 T_k}\right) \cos(\omega_k t)-i \sin(\omega_k t)\right);
\end{align}
indeed, for $\Gamma_k \geq 0$ this corresponds to the decomposition of the correlator 
that characterizes physical uncoupled thermal pseudomodes \cite{Lemmer2018,Somoza2019,Albarelli2025}.
The physical meaning of the latter is particularly transparent by moving to the frequency domain via Eq.(\ref{eq:spec}),
that is, looking at
\begin{equation}\label{eq:sw}
    \mathcal{S}^{{\scriptscriptstyle (\mathrm{II})}}(\omega)
    =  \frac{1}{2}\sum_{k=1}^{N}  \left|\left({\bf F}\right)_k\right|^2  
    \left(\frac{(1+\bar{n}_k)\Gamma_k}{\frac{\Gamma_k^2}{4}+(\omega-\omega_k)^2} 
    + \frac{\bar{n}_k \Gamma_k}{\frac{\Gamma_k^2}{4}+(\omega+\omega_k)^2}\right).
\end{equation}
Every pseudomode contributes with two Lorentzians of width $\Gamma_k$ and centered in $\pm \omega_k$;
both are weighted by the positive factor $\left|\left({\bf F}\right)_k\right|^2$, with an additional factor, respectively, $1+\bar{n}_k$
for the Lorentzian peaked at $\omega_k$,
and $\bar{n}_k$ for the one peaked at $-\omega_k$. For zero-temperature pseudomodes, $\bar{n}_k=0$,  
only the former contributions survive, so that $\mathcal{S}^{{\scriptscriptstyle (\mathrm{II})}}(\omega)$ 
reduces to a sum of Lorentzians centered at positive frequencies with positive weights.
Although, in principle, Eq.~(\ref{eq:sw}) can approximate any spectral function to arbitrary accuracy by increasing $N$, 
the restriction to Lorentzians with positive weights can require a large number of pseudomodes even for relatively simple spectral functions. 
Allowing for unphysical and coupled pseudomodes provides effective strategies for reducing the number of pseudomodes without compromising the accuracy of the approximation.

Taking uncoupled unphysical pseudomodes, we can still rely on Eqs.(\ref{eq:eig1}) and (\ref{eq:eigv1}), 
but now $\left({\bf F}\right)^*_{N+l} \neq \left({\bf F}\right)_{l}$ and $\Gamma_l \in \mathbbm{C}$, 
so that Eq.(\ref{eq:cwl}) includes complex coefficients $w_l$. As a result, moving to the frequency domain, 
one has
\begin{align}
    \mathcal{S}^{{\scriptscriptstyle (\mathrm{II})}}(\omega) =
   & -\sum_{l=1}^{2N} \frac{\mathfrak{R}\left[w_l \lambda_l\right]+\mathfrak{I}\left[w_l\right](\omega+\mathfrak{I}\left[\lambda_l\right])}
   {\mathfrak{R}\left[\lambda_l\right]^2+(\omega+\mathfrak{I}\left[\lambda_l\right])^2}
    \nonumber\\
    =&  \frac{1}{2}\sum_{k=1}^{N} 
    \mathfrak{R}\left[\Gamma_k \left({\bf F}\right)_k \left({\bf F}\right)_{N+k}\right]\left(\frac{(1+\bar{n}_k)}{\frac{\mathfrak{R}[\Gamma_k]^2}{4}+ (\omega-\tilde{\omega}_{k,+})^2} 
    + \frac{\bar{n}_k}{\frac{\mathfrak{R}[\Gamma_k]^2}{4}+(\omega+\tilde{\omega}_{k,-})^2}\right) \nonumber\\
  & -\sum_{k=1}^{N} 
    \mathfrak{I}\left[\left({\bf F}\right)_k \left({\bf F}\right)_{N+k}\right]\left(\frac{(1+\bar{n}_k)(\omega-\tilde{\omega}_{k,+})}{\frac{\mathfrak{R}[\Gamma_k]^2}{4}+(\omega-\tilde{\omega}_{k,+})^2} 
    + \frac{\bar{n}_k (\omega+\tilde{\omega}_{k,-})}{\frac{\mathfrak{R}[\Gamma_k]^2}{4}+(\omega+\tilde{\omega}_{k,-})^2}\right),
    \label{eq:sw2}
\end{align}
with 
\begin{equation}
\tilde{\omega}_{k,\pm} = \omega_k\pm\frac{\mathfrak{I}[\Gamma_k]}{2}.
\end{equation}
The terms proportional to $ \mathfrak{R}\left[\Gamma_k \left({\bf F}\right)_k \left({\bf F}\right)_{N+k}\right]$ 
thus retain the Lorentzian form, but their centers are shifted by the imaginary part of $\Gamma_k$, 
and their weights are no longer constrained to be positive.  
The new contributions, proportional to $\mathfrak{I}\left[\left({\bf F}\right)_k \left({\bf F}\right)_{N+k}\right]$, have numerators 
that depend linearly on frequency and therefore cannot be expressed as Lorentzians, 
which considerably enlarges the class of functions that can be represented with a fixed number of pseudomodes
compared to the physical uncoupled network.

Moving to coupled pseudomodes -- that is $g_{j,k} \neq 0$ in Eq.(\ref{eq:hbhb}), 
so that the matrix $M$ in Eq.(\ref{eq:mm}) is no longer diagonal -- 
we fix a zero-temperature initial pseudomode state, which guarantees stationarity $\mathcal{L}_B[\ketbra{0}{0}] =0$;
as discussed after Eq.(\ref{eq:thermeb}), this does not restrict the class of correlation functions that can be represented, 
since finite-temperature correlators of the original configuration can also be reproduced using zero-temperature pseudomodes.
Moreover, we now stick to physical pseudomodes, for which $\Gamma_k \geq 0$, 
so that the matrix $M$ in Eq.(\ref{eq:mm}) can be written as
\begin{equation}
 M  = \begin{pmatrix}
\alpha_1 & -i g_{1,2} &\ldots & -i g_{1,N} & 0 & 0 & \ldots &0\\
- i g^*_{1,2} &\alpha_2 &\ldots & -i g_{2,N} & 0 & 0 & \ldots &0 \\
\vdots & \vdots & \ddots  & \vdots & \vdots & \vdots & \ddots & \vdots\\
-i g^*_{1,N} & - i g^*_{2,N} & \ldots & \alpha_N & 0 & 0 & \ldots & 0\\
0 & 0 & \ldots &0 &\alpha^*_1 & i g^*_{1,2} &\ldots & i g^*_{1,N} \\
0 & 0 & \ldots &0 & i g_{1,2} & \alpha^*_2 &\ldots & i g^*_{2,N} \\
\vdots & \vdots & \ddots  & \vdots & \vdots & \vdots & \ddots & \vdots\\
0 & 0 & \ldots &0 &i g_{1,N} & i g_{2,N} & \ldots & \alpha^*_N
\end{pmatrix}, 
\end{equation}
with
\begin{equation}
    \alpha_k = -i \omega_k -\frac{\Gamma_k}{2}.
\end{equation}
As said, the decomposition in Eq.(\ref{eq:cwl}) is obtained after diagonalizing $M$: 
restricting to $N=2$ for the sake of simplicity\footnote{See \cite{Mascherpa2020} for the treatment with a generic $N$,
in the case of nearest-neighbor interaction.}, the eigenvalues are
\begin{equation}\label{eq:lk}
    \lambda_{\pm} = \frac{1}{2}\left(\alpha_1+\alpha_2 \pm \Delta\right),
    \quad \lambda_{1} = \lambda^*_{3}=\lambda_-, \,\,\lambda_{2} = \lambda^*_{4}=\lambda_+,
\end{equation}
with 
$$
\Delta = \sqrt{(\alpha_1-\alpha_2)^2 - 4|g_{12}|^2}
$$
and $M = S \mbox{diag}\left(\lambda_1,\ldots,\lambda_4\right) S^{-1}$, with 
\begin{equation}
    S = \begin{pmatrix}
i g_{1,2} & i g_{1,2} & 0 & 0 \\
\alpha_1-\lambda_-& \alpha_1-\lambda_+& 0  & 0 \\
0 & 0 & - i g^*_{1,2} & -i g^*_{1,2}\\
0 & 0 &  \alpha^*_1-\lambda^*_- &  \alpha^*_1-\lambda^*_+
\end{pmatrix}.
\end{equation}
Hence, Eq.(\ref{eq:aux1}) leads us to Eq.(\ref{eq:cwl}) with the exponents given by Eq.(\ref{eq:lk}) and
coefficients
\begin{equation}
    w_{1,2} = 
\frac{1}{2}
\left[
|\left({\bf F}\right)_{1}|^2+|\left({\bf F}\right)_{2}|^2
\mp
\frac{
(\alpha_1-\alpha_2)(|\left({\bf F}\right)_{1}|^2-|\left({\bf F}\right)_{2}|^2)
+
4i\mathfrak{R}\left[
\left({\bf F}\right)_{1}\left({\bf F}\right)_{2}^* g_{12}
\right]
}{\Delta}
\right],
\end{equation}
while $w_{3,4} = 0$,
where we used that $\left({\bf F}\right)^*_{N+k} = \left({\bf F}\right)_{k}$ and Eq.(\ref{eq:bkbl}) with $\bar{n}_k=0$.
Also in this case, we thus have that the decomposition of the correlator in Eq.(\ref{eq:cwl}) has complex coefficients $w_l$,
so that its Fourier transform acquires the more general structure displayed in the first line of Eq.(\ref{eq:sw2}).
We have Lorentzian contributions with centers shifted by the imaginary part of $\Delta$ and real weights, along
with contributions with a linear dependence on the frequency at the numerator and weighted by $\mathfrak{I}[w_l]$.
Despite the different roles played by the network parameters, coupled physical pseudomodes 
provide an enrichment of the class of spectral functions that can be represented with a fixed number $N$ of pseudomodes, 
analogous to that obtained by allowing unphysical pseudomodes.
While the latter provide a more direct connection between the network parameters and the structural properties of the spectrum, 
physical coupled pseudomodes ensure a well-defined dynamics for the enlarged $S+B$ system; 
indeed, the specific application will determine which of the two approaches is more convenient.

\section{Conclusions} \label{sec:con}
In this work, we have extended the equivalence theorem underlying the
pseudomode approach to a general setting including a GKLS dynamics for the
open system and a possibly non-GKLS, non-Hermitian dynamics for the
pseudomode environment. Our algebraic derivation shows that, for bosonic Gaussian
environments, the equality of the one- and two-time correlators of
the environmental interaction operators is sufficient to guarantee the
equivalence of the reduced system dynamics in the original and pseudomode configurations,
also providing a direct interpretation of unphysical pseudomodes in terms of
the corresponding dilation of the non-GKLS dynamics.
We have then discussed how to construct pseudomode networks associated with given environmental correlators in some simple, yet relevant scenarios, that is, for physical and unphysical uncoupled pseudomodes, as well as for two coupled physical pseudomodes. 
Both unphysical and coupled pseudomodes enlarge the class of spectral functions that can be
represented with a fixed number of modes, with respect to the case of uncoupled physical pseudomodes, 
where one is limited to the combination of Lorentzians with positive weights.

Before concluding, we would like to point out two possible extensions of the pseudomode framework.
The first concerns non-Gaussian environments: 
in this case, higher-order environmental correlators are no longer determined by the one- and two-time ones, and the equivalence
condition has to be formulated in terms of the infinite hierarchy of the
multitime correlators. In this respect, one could still incorporate general non-Gaussian environments in a perturbative way, 
relying on expansions of the generator of the reduced dynamics that at order $n$ 
only involve $n$-time correlators \cite{Tamascelli2018,Gasbarri2018,Colla2025}.
Even more, non-Gaussianity due to nonlinear system-environment
interaction operators can be accounted for nonperturbatively, 
by introducing interaction operators in the pseudomode configuration that have 
the same dependence on the creation and annihilation operators as those of the original configuration \cite{Zhang2025}.

The second extension concerns a systematic characterization of the extent to which pseudomodes 
can be used to extract information about the environment itself.
This possibility relies on the reformulation of the time-evolved observables of a Gaussian environment 
via the environmental correlation function 
and multi-time expectation values of open-system quantities \cite{Kato2016,Gribben2022}, 
and it has already been exploited to study thermodynamical quantities in the strong coupling, non-Markovian regime \cite{Menczel2024,Albarelli2025}.

\section*{Acknowledgments}
It is our pleasure to thank Darek Chru\'{s}ci\'{n}ski, Mi{\l}osz Michalski, Gniewko Sarbicki, Kasia Siudzi\'{n}ska
and Agnieszka G\'{o}rska-Pukownik for their warm hospitality and for ensuring such a stimulating environment 
during the 57th Symposium of Mathematical Physics. 
We would also like to thank Dario Tamascelli for many interesting past, present and future discussions about pseudomodes.
This work was supported by COST Action CA23115, “Relativistic Quantum Information.”\\

\newpage

\appendix
\renewcommand{\theequation}{A\arabic{equation}} 
\setcounter{equation}{0}

\section{Proof of Lemmas \ref{lem:lem1} and \ref{lem:lem3}}

We first provide the proof of Lemma \ref{lem:lem1}, by demonstrating the identity
\begin{align}
\frac{d}{d t}\mbox{Tr}_{SB{\mathcal{E}_{\!\scriptscriptstyle S}}{\mathcal{E}_{\!\scriptscriptstyle B}}}\left\{\widehat{X}^{(h)}_{SB}(t)\rho^{{\scriptscriptstyle (\mathrm{III})}}_{SB{\mathcal{E}_{\!\scriptscriptstyle S}}{\mathcal{E}_{\!\scriptscriptstyle B}}}(0)\right\}
=&\mbox{Tr}_{SB{\mathcal{E}_{\!\scriptscriptstyle S}}{\mathcal{E}_{\!\scriptscriptstyle B}}}\left\{\mathcal{L}_{SB}^{(h)}(t)\left[\widehat{X}^{(h)}_{SB}(t)\right] \rho^{{\scriptscriptstyle (\mathrm{III})}}_{SB{\mathcal{E}_{\!\scriptscriptstyle S}}{\mathcal{E}_{\!\scriptscriptstyle B}}}(0)\right\},  \label{eq:duall}
\end{align}
with, for a generic $S\mbar B$ operator $\widehat{X}_{SB}$, 
\begin{eqnarray}
\widehat{X}^{(h)}_{SB}(t) &=& \widehat{Q}^{-1}_{SB{\mathcal{E}_{\!\scriptscriptstyle S}}{\mathcal{E}_{\!\scriptscriptstyle B}}}(t)\left(\widehat{X}_{SB}\otimes \mathbbm{1}_{{\mathcal{E}_{\!\scriptscriptstyle S}}}\otimes \mathbbm{1}_{{\mathcal{E}_{\!\scriptscriptstyle B}}}\right)\widehat{Q}_{SB{\mathcal{E}_{\!\scriptscriptstyle S}}{\mathcal{E}_{\!\scriptscriptstyle B}}}(t) \label{eq:xhsb}\\
\mathcal{L}_{SB}^{(h)}(t)\left[\widehat{X}\right] &=&  i \left[\widehat{H}^{(h)}_{SB}(t),\widehat{X}\right] \\
&&+\sum_{j=1}^{m} \gamma_{S,j}(t) \left( \widehat{L}^{(h)\dagger}_{S,j}(t) \widehat{X} \widehat{L}^{(h)}_{S,j}(t)
-\frac{1}{2} \left\{\widehat{L}^{(h)\dagger}_{S,j}(t)\widehat{L}^{(h)}_{S,j}(t), \widehat{X}\right\}\right)\nonumber\\
&&+\sum_{i=1}^n \gamma_{B,i} \llrr{ \widehat{L}^{(h)\dagger}_{B,i}(t) \widehat{X} \widehat{L}_{B,i}^{(h)}(t)
    -\frac{1}{2} \left \{ \widehat{L}_{B,i}^{(h)\dagger}(t) \widehat{L}^{(h)}_{B,i}(t), \widehat{X} \right \}} ,\nonumber
\end{eqnarray}
where in $\widehat{L}^{(h)}_{S,j}(t)$ ($\widehat{L}^{(h)}_{B,i}(t)$) a tensor product with $\mathbbm{1}_B$ ($\mathbbm{1}_S$) is implied
and the time dependence due to $\widehat{Q}_{SB{\mathcal{E}_{\!\scriptscriptstyle S}}{\mathcal{E}_{\!\scriptscriptstyle B}}}(t)$ is in addition to the one possibly already present in $\widehat{L}_{S,j}(t)$ -- see Eq.(\ref{eq:dss}).
Indeed, Eq.(\ref{eq:duall}) implies Eq.(\ref{eq:ug32}), once we set $\rho^{{\scriptscriptstyle (\mathrm{III})}}_{SB}(0) = \rho^{{\scriptscriptstyle (\mathrm{II})}}_{SB}(0)$, as immediately seen by using the cyclicity of the trace and
$\widehat{Q}_{SB{\mathcal{E}_{\!\scriptscriptstyle S}}{\mathcal{E}_{\!\scriptscriptstyle B}}}(t) \widehat{Q}^{-1}_{SB{\mathcal{E}_{\!\scriptscriptstyle S}}{\mathcal{E}_{\!\scriptscriptstyle B}}}(t) = \mathbbm{1}_{SB{\mathcal{E}_{\!\scriptscriptstyle S}}{\mathcal{E}_{\!\scriptscriptstyle B}}}$ to get -- compare with Eq.(\ref{eq:gkls2}) --
\begin{eqnarray}
&&\mbox{Tr}_{SB{\mathcal{E}_{\!\scriptscriptstyle S}}{\mathcal{E}_{\!\scriptscriptstyle B}}}\left\{\widehat{X}^{(h)}_{SB}(t)\rho^{{\scriptscriptstyle (\mathrm{III})}}_{SB{\mathcal{E}_{\!\scriptscriptstyle S}}{\mathcal{E}_{\!\scriptscriptstyle B}}}(0)\right\} =
\mbox{Tr}_{SB}\left\{\widehat{X}_{SB}\rho^{{\scriptscriptstyle (\mathrm{III})}}_{SB}(t)\right\} \label{eq:dual2}\\
&&\mbox{Tr}_{SB{\mathcal{E}_{\!\scriptscriptstyle S}}{\mathcal{E}_{\!\scriptscriptstyle B}}}\left\{\mathcal{L}_{SB}^{(h)}(t)\left[\widehat{X}^{(h)}_{SB}(t)\right] \rho^{{\scriptscriptstyle (\mathrm{III})}}_{SB{\mathcal{E}_{\!\scriptscriptstyle S}}{\mathcal{E}_{\!\scriptscriptstyle B}}}(0)\right\}= \mbox{Tr}_{SB}\left\{\widehat{X}_{SB}\left(-i \left[\widehat{H}_{SB}(t), \rho^{{\scriptscriptstyle (\mathrm{III})}}_{SB}(t)\right] + \right.\right.\nonumber\\
&&\left.+\mathcal{D}_S(t)\otimes \mathcal{I}_B\left[\rho^{{\scriptscriptstyle (\mathrm{III})}}_{SB}(t)\right] 
+ \mathcal{I}_S \otimes \mathcal{D}_B\left[\rho^{{\scriptscriptstyle (\mathrm{III})}}_{SB}(t)\right]\right)\Big\}. \nonumber
\end{eqnarray}

Now, Eq.(\ref{eq:duall}) can be proven by means of the standard input-output formalism \cite{Gardiner2004}.
Starting from Eqs.(\ref{eq:qsbee}) and (\ref{eq:xhsb}), we have
\begin{align}
\frac{d}{d t} \widehat{X}^{(h)}_{SB}(t) &= i \left[ \widehat{Q}^{-1}_{SB{\mathcal{E}_{\!\scriptscriptstyle S}}{\mathcal{E}_{\!\scriptscriptstyle B}}}(t)\widehat{H}_{SB{\mathcal{E}_{\!\scriptscriptstyle S}}{\mathcal{E}_{\!\scriptscriptstyle B}}}(t) \widehat{Q}_{SB{\mathcal{E}_{\!\scriptscriptstyle S}}{\mathcal{E}_{\!\scriptscriptstyle B}}}(t),
\widehat{X}^{(h)}_{SB}(t) \right]  \nonumber\\
&=  i \left[\widehat{H}^{(h)}_{SB}(t) 
+ \widehat{V}^{(h)}_{S{\mathcal{E}_{\!\scriptscriptstyle S}}}(t)
+  \widehat{V}^{(h)}_{B{\mathcal{E}_{\!\scriptscriptstyle B}}}(t) ,
\widehat{X}^{(h)}_{SB}(t) \right] \label{eq:l11}
\end{align}
where in the second equality we used that 
\begin{equation}\label{eq:key1}
\left[\widehat{A}, \widehat{B}\right] = 0\,\,\Longrightarrow \,\, 
\left[\widehat{Q}^{-1}_{SB{\mathcal{E}_{\!\scriptscriptstyle S}}{\mathcal{E}_{\!\scriptscriptstyle B}}}(t)\widehat{A}\widehat{Q}_{SB{\mathcal{E}_{\!\scriptscriptstyle S}}{\mathcal{E}_{\!\scriptscriptstyle B}}}(t), \widehat{Q}^{-1}_{SB{\mathcal{E}_{\!\scriptscriptstyle S}}{\mathcal{E}_{\!\scriptscriptstyle B}}}(t)\widehat{B}\widehat{Q}_{SB{\mathcal{E}_{\!\scriptscriptstyle S}}{\mathcal{E}_{\!\scriptscriptstyle B}}}(t)\right] = 0
\end{equation}
and we defined \footnote{Note the swapped order between the creation/annihilation operators and the operators referring to $B$, which is indeed justified by Eq.(\ref{eq:key1})
and which is useful for the following calculation.}
\begin{eqnarray}
  \widehat{V}^{(h)}_{S{\mathcal{E}_{\!\scriptscriptstyle S}}}(t) &=& \widehat{Q}^{-1}_{SB{\mathcal{E}_{\!\scriptscriptstyle S}}{\mathcal{E}_{\!\scriptscriptstyle B}}}(t)\widehat{V}_{S{\mathcal{E}_{\!\scriptscriptstyle S}}}(t) \widehat{Q}_{SB{\mathcal{E}_{\!\scriptscriptstyle S}}{\mathcal{E}_{\!\scriptscriptstyle B}}}(t) \nonumber\\
 &=& i \sum^{m}_{j=1}  \sqrt{\frac{\gamma_{S,j}(t)}{2 \pi}}
\int_{-\infty}^{\infty}\hspace{-5pt} d \omega 
\left(\widehat{b}^{(h)\dag}_{{\mathcal{E}_{\!\scriptscriptstyle S}}}(t,\omega, j)\widehat{L}^{(h)}_{S,j}(t)  - \widehat{L}^{(h)\dag}_{S,j}(t)
\widehat{b}^{(h)}_{{\mathcal{E}_{\!\scriptscriptstyle S}}}(t,\omega, j)\right), \nonumber\\
\widehat{V}^{(h)}_{B{\mathcal{E}_{\!\scriptscriptstyle B}}}(t) &=& \widehat{Q}^{-1}_{SB{\mathcal{E}_{\!\scriptscriptstyle S}}{\mathcal{E}_{\!\scriptscriptstyle B}}}(t)\widehat{V}_{B{\mathcal{E}_{\!\scriptscriptstyle B}}} \widehat{Q}_{SB{\mathcal{E}_{\!\scriptscriptstyle S}}{\mathcal{E}_{\!\scriptscriptstyle B}}}(t)\nonumber\\
 &=&  i  \sum^{n}_{i=1}  \sqrt{\frac{\gamma_{B,i}}{2 \pi}}
\int_{-\infty}^{\infty}\hspace{-5pt} d \omega \left(
\widehat{b}^{(h)\dag}_{{\mathcal{E}_{\!\scriptscriptstyle B}}}(t,\omega, i)\widehat{L}^{(h)}_{B,i}(t)  - \widehat{L}^{(h)\dag}_{B,i}(t)
\widehat{b}^{(h)}_{{\mathcal{E}_{\!\scriptscriptstyle B}}}(t,\omega, i)\right),\nonumber
\end{eqnarray}
where, indeed, 
\begin{align}
 \widehat{b}^{(h)}_{{\mathcal{E}_{\!\scriptscriptstyle S}}}(t,\omega', j) &=  \widehat{Q}^{-1}_{SB{\mathcal{E}_{\!\scriptscriptstyle S}}{\mathcal{E}_{\!\scriptscriptstyle B}}}(t)\widehat{b}_{{\mathcal{E}_{\!\scriptscriptstyle S}}}(\omega', j) \widehat{Q}_{SB{\mathcal{E}_{\!\scriptscriptstyle S}}{\mathcal{E}_{\!\scriptscriptstyle B}}}(t), \nonumber\\
\widehat{b}^{(h)}_{{\mathcal{E}_{\!\scriptscriptstyle B}}}(t,\omega, i) &=  \widehat{Q}^{-1}_{SB{\mathcal{E}_{\!\scriptscriptstyle S}}{\mathcal{E}_{\!\scriptscriptstyle B}}}(t)\widehat{b}_{{\mathcal{E}_{\!\scriptscriptstyle B}}}(\omega, i) \widehat{Q}_{SB{\mathcal{E}_{\!\scriptscriptstyle S}}{\mathcal{E}_{\!\scriptscriptstyle B}}}(t).\nonumber
\end{align}
The latter satisfies -- using once more Eq.(\ref{eq:key1}), along with Eq.(\ref{eq:CCR}) --
\begin{align}
\frac{d}{ dt} \widehat{b}^{(h)}_{{\mathcal{E}_{\!\scriptscriptstyle B}}}(t,\omega, i) &= - i \omega \widehat{b}^{(h)}_{{\mathcal{E}_{\!\scriptscriptstyle B}}}(t,\omega, i) + i \left[ \widehat{V}^{(h)}_{B{\mathcal{E}_{\!\scriptscriptstyle B}}}(t) ,  \widehat{b}^{(h)}_{{\mathcal{E}_{\!\scriptscriptstyle B}}}(t,\omega, i)\right] \nonumber\\
&= - i \omega \widehat{b}^{(h)}_{{\mathcal{E}_{\!\scriptscriptstyle B}}}(t,\omega, i) +  \sqrt{\frac{\gamma_{B,i}}{2 \pi}} \widehat{L}^{(h)}_{B,i}(t), \nonumber
\end{align}
which is solved by
\begin{equation}
\widehat{b}^{(h)}_{{\mathcal{E}_{\!\scriptscriptstyle B}}}(t,\omega, i) = 
e^{- i \omega t} \, \widehat{b}_{{\mathcal{E}_{\!\scriptscriptstyle B}}}(\omega, i) + \sqrt{\frac{\gamma_{B,i}}{2 \pi}} \int_0^t d\tau e^{-i \omega (t -\tau)} \widehat{L}^{(h)}_{B,i}(\tau) \label{eq:p1};
\end{equation}	
proceeding in an analogous way for $\widehat{b}^{(h)}_{{\mathcal{E}_{\!\scriptscriptstyle S}}}(t,\omega, j)$, we get 
\begin{equation}
\widehat{b}^{(h)}_{{\mathcal{E}_{\!\scriptscriptstyle S}}}(t,\omega, j) = 
e^{- i \omega t} \,\widehat{b}_{{\mathcal{E}_{\!\scriptscriptstyle S}}}(\omega, j) +  \int_0^t d\tau \sqrt{\frac{\gamma_{S,j}(\tau)}{2 \pi}} e^{-i \omega (t -\tau)} \widehat{L}^{(h)}_{S,j}(\tau). \label{eq:p2}
\end{equation}	
We now introduce the input-field operators $\hat{b}_{in,{\mathcal{E}_{\!\scriptscriptstyle B}}}(t, j)$ on $\mathcal{H}_{{\mathcal{E}_{\!\scriptscriptstyle B}}}$,
defined by
\begin{equation}\label{eq:bine}
\hat{b}_{in,{\mathcal{E}_{\!\scriptscriptstyle B}}}(t, i) = \frac{1}{\sqrt{2 \pi}} \int_{-\infty}^{\infty} d \omega e^{- i \omega t} \hat{b}_{{\mathcal{E}_{\!\scriptscriptstyle B}}}(\omega, i),
\end{equation}
and that satisfy the commutation relations
\begin{align}
&\left[\hat{b}_{in,{\mathcal{E}_{\!\scriptscriptstyle B}}}(t,i), \hat{b}^{\dag}_{in,{\mathcal{E}_{\!\scriptscriptstyle B}}}(s,i')\right] = \delta_{i i'}\delta(t-s), \nonumber\\
& \left[\hat{b}_{in,{\mathcal{E}_{\!\scriptscriptstyle B}}}(t,i), \hat{b}_{in,{\mathcal{E}_{\!\scriptscriptstyle B}}}(s,i')\right] = 0 \quad \forall t,s \geq 0;\label{eq:inou}
\end{align}
and analogously for the input-field operators $\hat{b}_{in,{\mathcal{E}_{\!\scriptscriptstyle S}}}(t, j)$ on $\mathcal{H}_{{\mathcal{E}_{\!\scriptscriptstyle S}}}$.
Then, replacing Eqs.(\ref{eq:p1}) and (\ref{eq:p2}) in Eq.(\ref{eq:l11}), and using Eq.(\ref{eq:bine}) and the analogous for $\hat{b}_{in,{\mathcal{E}_{\!\scriptscriptstyle S}}}(t, j)$,
along with the formal identities\footnote{Among other things, quantum stochastic calculus
avoids using such identities.}
\begin{equation}\label{eq:formal}
\int_{-\infty}^{\infty} e^{- i \omega(t - \tau)} = 2 \pi \delta(t -\tau), \quad \int_{0}^t d \tau f(t) \delta(t-\tau) = \frac{1}{2} f(t),
\end{equation}
 we end up with
\begin{align}
&\frac{d}{d t} \widehat{X}^{(h)}_{SB}(t) =  \mathcal{L}_{SB}^{(h)}(t)\left[\widehat{X}^{(h)}_{SB}(t) \right] \label{eq:endup}\\
&+ \sum_{j=1}^{m} \sqrt{\gamma_{S,j}(t)}\left( \hat{b}^{\dag}_{in,{\mathcal{E}_{\!\scriptscriptstyle S}}}(t, j)\left[\widehat{X}^{(h)}_{SB}(t), \widehat{L}^{(h)}_{S,j}(t) \right] 
-\left[\widehat{X}^{(h)}_{SB}(t), \widehat{L}^{(h)\dag}_{S,j}(t) \right] \hat{b}_{in,{\mathcal{E}_{\!\scriptscriptstyle S}}}(t, j) \right) \nonumber\\
&+ \sum_{i=1}^{n} \sqrt{\gamma_{B,i}}\left( \hat{b}^{\dag}_{in,{\mathcal{E}_{\!\scriptscriptstyle B}}}(t, i)\left[\widehat{X}^{(h)}_{SB}(t), \widehat{L}^{(h)}_{B,i}(t) \right] 
-\left[\widehat{X}^{(h)}_{SB}(t), \widehat{L}^{(h)\dag}_{B,i}(t) \right] \hat{b}_{in,{\mathcal{E}_{\!\scriptscriptstyle B}}}(t, i) \right), \nonumber
\end{align}
which leads to Eq.(\ref{eq:duall}), since $\rho^{{\scriptscriptstyle (\mathrm{III})}}_{SB{\mathcal{E}_{\!\scriptscriptstyle S}}{\mathcal{E}_{\!\scriptscriptstyle B}}}(0)$ is as in Eq.(\ref{eq:rho30}) and the input-field operators satisfy
\begin{equation}\label{eq:bin0}
\hat{b}_{in,{\mathcal{E}_{\!\scriptscriptstyle B}}}(t, i) \ket{0}_{{\mathcal{E}_{\!\scriptscriptstyle B}}} = \hat{b}_{in,{\mathcal{E}_{\!\scriptscriptstyle S}}}(t, j) \ket{0}_{{\mathcal{E}_{\!\scriptscriptstyle S}}}
= {}_{\mathcal{E}_{\!\scriptscriptstyle B}}\!\bra{0} \hat{b}^{\dag}_{in,{\mathcal{E}_{\!\scriptscriptstyle B}}}(t, i) = {}_{\mathcal{E}_{\!\scriptscriptstyle S}}\!\bra{0} \hat{b}^{\dag}_{in,{\mathcal{E}_{\!\scriptscriptstyle S}}}(t, j) = 0.
\end{equation}
\unskip\nobreak\hfill $\square$\\

The proof of Lemma \ref{lem:lem3} is obtained along the same lines, by dilating the evolution of $\rho^{{\scriptscriptstyle (\mathrm{I})}}_{SE}(t)$
to $S\mbar E \mbar {\mathcal{E}_{\!\scriptscriptstyle S}}$, this time to the unitary overall dynamics (compare with Eq.(\ref{eq:qsbee}))
\begin{equation}\label{eq:seei}
\widehat{U}_{SE{\mathcal{E}_{\!\scriptscriptstyle S}}}(t) = T_{\leftarrow} e^{-i\int_{0}^t d s\widehat{H}_{SE{\mathcal{E}_{\!\scriptscriptstyle S}}}(s)}.
\end{equation}



\section{Proof of Lemma \ref{lem:lem2}}

Defining
\begin{equation}\label{eq:xhb}
\widehat{X}^{(h)}_{B}(t) = \widehat{Q}^{-1}_{B{\mathcal{E}_{\!\scriptscriptstyle B}}}(t) \widehat{X}_{B} \widehat{Q}_{B{\mathcal{E}_{\!\scriptscriptstyle B}}}(t),
\end{equation}
the time derivative of the argument of the trace at l.h.s. of Eq.(\ref{eq:l2}) can be evaluated exactly as Eq.(\ref{eq:endup}), ending up with
\begin{eqnarray}
&&\frac{d}{d t}\widehat{X}^{(h)}_{B}(t+s)\widehat{Y}^{(h)}_{B}(s) 
= \Biggl( \mathcal{L}_{B}^{(h)}(t+s)\left[\widehat{X}^{(h)}_{B}(t+s) \right]\nonumber\\
&&+ \sum_{i=1}^{n} \sqrt{\gamma_{B,i}}\left( \hat{b}^{\dag}_{in,{\mathcal{E}_{\!\scriptscriptstyle B}}}(t+s, i)\left[\widehat{X}^{(h)}_{B}(t+s), \widehat{L}^{(h)}_{B,i}(t+s) \right] \right.  \nonumber\\
&&\left.-\left[\widehat{X}^{(h)}_{B}(t+s), \widehat{L}^{(h)\dag}_{B,i}(t+s) \right] \hat{b}_{in,{\mathcal{E}_{\!\scriptscriptstyle B}}}(t+s, i) \right) \Biggr)\widehat{Y}^{(h)}_{B}(s), 
\end{eqnarray}
where
\begin{align}
\mathcal{L}_{B}^{(h)}(t)\left[\widehat{X}\right] =&  \,i \left[\widehat{H}^{(h)}_{B}(t),\widehat{X}\right] \nonumber\\
& + \sum_{i=1}^n \gamma_{B,i} \llrr{ \widehat{L}^{(h)\dagger}_{B,i}(t) \widehat{X} \widehat{L}_{B,i}^{(h)}(t)
    -\frac{1}{2} \left \{ \widehat{L}_{B,i}^{(h)\dagger}(t) \widehat{L}^{(h)}_{B,i}(t), \widehat{X} \right \}}. \nonumber
\end{align}

The commutativity relations of the input operators, see Eq.(\ref{eq:inou}), 
and the fact that $\widehat{Y}^{(h)}_{B}(s)$ depends only on input fields up to time $s$
imply that~\cite{Gardiner2004}
\begin{equation}
\left[ \hat{b}_{in,{\mathcal{E}_{\!\scriptscriptstyle B}}}(t+s, i), \widehat{Y}^{(h)}_{B}(s) \right] = 0 \quad \forall t > 0,
\end{equation}
so that taking the expectation value on $\rho_B(0)\otimes\ketbrasub{0}{0}{\mathcal{E}_{\!\scriptscriptstyle B}}$ and using Eq.(\ref{eq:bin0}), we get 
(defining the derivative by continuity for $t=0$)
\begin{eqnarray}
&&\frac{d}{d t}\Tr_{B {\mathcal{E}_{\!\scriptscriptstyle B}}} \left\{\widehat{X}^{(h)}_{B}(t+s)
 \widehat{Y}^{(h)}_{B}(s)
\left(\rho_B(0)\otimes \ketbrasub{0}{0}{\mathcal{E}_{\!\scriptscriptstyle B}}\right) \right\} \label{eq:treeq}\\
&&= \Tr_{B {\mathcal{E}_{\!\scriptscriptstyle B}}} \left\{ \mathcal{L}_{B}^{(h)}(t+s)\left[\widehat{X}^{(h)}_{B}(t+s) \right] \widehat{Y}^{(h)}_{B}(s)
\left(\rho_B(0)\otimes \ketbrasub{0}{0}{\mathcal{E}_{\!\scriptscriptstyle B}}\right) \right\} \nonumber\\
&& =\Tr_{B {\mathcal{E}_{\!\scriptscriptstyle B}}} \left\{ \mathcal{L}^{(d)}_{B}\left[\widehat{X}_{B}\right]  \widehat{Q}_{B{\mathcal{E}_{\!\scriptscriptstyle B}}}(t+s)\widehat{Y}^{(h)}_{B}(s)
\left(\rho_B(0)\otimes \ketbrasub{0}{0}{\mathcal{E}_{\!\scriptscriptstyle B}}\right) \widehat{Q}^{-1}_{B{\mathcal{E}_{\!\scriptscriptstyle B}}}(t+s) \right\},\nonumber
\end{eqnarray}
where in the second equality we used Eq.(\ref{eq:xhb}) and we introduced the dual generator $\mathcal{L}^{(d)}_B$, defined by 
$$
\mbox{Tr}_B\left\{\mathcal{L}^{(d)}_B\left[\widehat{X}_B\right] \rho_B\right\} = 
\mbox{Tr}_B\left\{\widehat{X}_B \mathcal{L}_B\left[\rho_B\right]\right\} \quad \forall \widehat{X}_B, \,\,\forall\rho_B,
$$
which then reads
$$
\mathcal{L}^{(d)}_B\left[\widehat{X}_B\right] = i \left[\widehat{H}_B, \rho_B\right] 
+  \sum_{i=1}^n \gamma_{B,i} \llrr{ \widehat{L}^{\dagger}_{B,i} \rho_{B} \widehat{L}_{B,i}
    -\frac{1}{2} \left \{ \widehat{L}_{B,i}^\dagger \widehat{L}_{B,i}, \rho_{B} \right \}}.
$$

Considering the action of the dual generator on the basis of $B$ operators $\left\{\widehat{M}_{a b, B}\right\}_{a,b}$
with
$$
\widehat{M}_{a b, B} = \ketbra{\psi_a}{\psi_b},
$$ where 
$\left\{\ket{\psi_a}\right\}_{a}$ is a basis of the Hilbert space $\mathcal{H}_B$,
one has \cite{Carmichael1993}
\begin{equation}\label{eq:lmat}
\mathcal{L}^{(d)}_B\left[\widehat{M}_{a b, B} \right] = \sum_{c d} W_{ab}^{cd} \widehat{M}_{c d, B} \quad  W_{ab}^{cd} = 
\bra{\psi_c}\mathcal{L}^{(d)}_B\left[\ketbra{\psi_{a}}{\psi_b}\right] \ket{\psi_d}.
\end{equation}
Thus, Eq.(\ref{eq:treeq}) implies that the correlators
$$
\left \langle  \widehat{M}^{(h)}_{a b, B}(t+s)
\widehat{Y}^{(h)}_{B}(s) \right \rangle 
= \mbox{Tr}_{B {\mathcal{E}_{\!\scriptscriptstyle B}}}\left\{  \widehat{M}^{(h)}_{a b, B}(t+s)\widehat{Y}^{(h)}_{B}(s) \left(\rho_B(0)\otimes \ketbrasub{0}{0}{\mathcal{E}_{\!\scriptscriptstyle B}}\right) \right\}
$$
satisfy the following system of equations:
\begin{equation}
\frac{d}{d t}\left \langle  \widehat{M}^{(h)}_{a b, B}(t+s)
\widehat{Y}^{(h)}_{B}(s) \right \rangle = \sum_{c d} W_{ab}^{cd}\left \langle  \widehat{M}^{(h)}_{c d, B}(t+s)
\widehat{Y}^{(h)}_{B}(s) \right \rangle. \label{eq:sys}
\end{equation} 

On the other hand, taking the time derivative of the r.h.s of Eq.(\ref{eq:l2}), we get 
$$
\frac{d}{d t}\Tr_B \left\{\widehat{X}_{B}e^{\mathcal{L}_{B}t}\left[ \widehat{Y}_{B} e^{\mathcal{L}_B s}\left[
\rho_{B}(0)\right]\right]\right\} = \Tr_B \left\{\widehat{X}_{B}\mathcal{L}_{B}\left[e^{\mathcal{L}_{B}t}\left[ \widehat{Y}_{B} e^{\mathcal{L}_B s}\left[
\rho_{B}(0)\right]\right]\right]\right\},
$$
and using once again the dual $\mathcal{L}^{(d)}_B$ and Eq.(\ref{eq:lmat}), one sees that the correlators
$$
\left \langle  \widehat{M}_{a b, B}(t+s)
\widehat{Y}_{B}(s) \right \rangle 
=  \Tr_B \left\{\widehat{M}_{a b, B}e^{\mathcal{L}_{B}t}\left[ \widehat{Y}_{B} e^{\mathcal{L}_B s}\left[
\rho_{B}(0)\right]\right]\right\}
$$
satisfy the same system of equations -- Eq.(\ref{eq:sys}) -- as $\left \langle  \widehat{M}^{(h)}_{a b, B}(t+s) \widehat{Y}^{(h)}_{B}(s) \right \rangle$.
Since also the initial condition is the same
$$
\left \langle  \widehat{M}^{(h)}_{a b, B}(s) \widehat{Y}^{(h)}_{B}(s) \right \rangle = \left \langle  \widehat{M}_{a b, B}(s)
\widehat{Y}_{B}(s) \right \rangle,
$$
as follows from Lemma \ref{lem:lem1} applied to the case of trivial system $S$ and auxiliary environment ${\mathcal{E}_{\!\scriptscriptstyle S}}$, 
i.e., $\widehat{H}_S(t) = \widehat{A}_{S,r}(t)=\widehat{L}_{S,j}(t) = \widehat{H}_{{\mathcal{E}_{\!\scriptscriptstyle S}}} = \widehat{0}$,
we conclude that
$$
\left \langle  \widehat{M}^{(h)}_{a b, B}(t+s) \widehat{Y}^{(h)}_{B}(s) \right \rangle = \left \langle  \widehat{M}_{a b, B}(t+s)
\widehat{Y}_{B}(s) \right \rangle,
$$
which implies Eq.(\ref{eq:l2}), as seen by decomposing $\widehat{X}_B$ on the basis $\left\{\widehat{M}_{a b, B} \right\}_{a,b}$.
\unskip\nobreak\hfill $\square$\\

\section{Proof of the extended equivalence theorem of Sec.\ref{sec:lemma}}

Consider the global evolution of the quadripartite configuration ${(\mathrm{III})}$ introduced in Lemma \ref{lem:lem1}, 
and take the interaction-picture evolution operator
$$
\widehat{Q}^{\mathit{I}}_{SB{\mathcal{E}_{\!\scriptscriptstyle S}}{\mathcal{E}_{\!\scriptscriptstyle B}}}(t) = e^{i (\widehat{H}_{B{\mathcal{E}_{\!\scriptscriptstyle B}}}+\widehat{H}_{{\mathcal{E}_{\!\scriptscriptstyle S}}}) t}\widehat{Q}_{SB{\mathcal{E}_{\!\scriptscriptstyle S}}{\mathcal{E}_{\!\scriptscriptstyle B}}}(t),
$$
where recall that $\widehat{H}_{B{\mathcal{E}_{\!\scriptscriptstyle B}}}$ is defined in Eq.(\ref{eq:bet}).
Since, using $e^{i (\widehat{H}_{B{\mathcal{E}_{\!\scriptscriptstyle B}}}+\widehat{H}_{{\mathcal{E}_{\!\scriptscriptstyle S}}}) t}e^{-i (\widehat{H}_{B{\mathcal{E}_{\!\scriptscriptstyle B}}}+\widehat{H}_{{\mathcal{E}_{\!\scriptscriptstyle S}}}) t} = \mathbbm{1}_{SB{\mathcal{E}_{\!\scriptscriptstyle S}}{\mathcal{E}_{\!\scriptscriptstyle B}}}$
that of course holds also for $\widehat{H}_{B{\mathcal{E}_{\!\scriptscriptstyle B}}}\neq\widehat{H}^{\dagger}_{B{\mathcal{E}_{\!\scriptscriptstyle B}}}$, we have
\begin{align}
\frac{d}{d t} \widehat{Q}^{\mathit{I}}_{SB{\mathcal{E}_{\!\scriptscriptstyle S}}{\mathcal{E}_{\!\scriptscriptstyle B}}}(t) = &
 -i \left(e^{i (\widehat{H}_{B{\mathcal{E}_{\!\scriptscriptstyle B}}}+\widehat{H}_{{\mathcal{E}_{\!\scriptscriptstyle S}}}) t} \widehat{H}_{SB{\mathcal{E}_{\!\scriptscriptstyle S}}{\mathcal{E}_{\!\scriptscriptstyle B}}}(t)e^{-i (\widehat{H}_{B{\mathcal{E}_{\!\scriptscriptstyle B}}}+\widehat{H}_{{\mathcal{E}_{\!\scriptscriptstyle S}}}) t} \right. \nonumber\\
&- \left. \widehat{H}_{B{\mathcal{E}_{\!\scriptscriptstyle B}}} - \widehat{H}_{{\mathcal{E}_{\!\scriptscriptstyle S}}}\right)\widehat{Q}^{\mathit{I}}_{SB{\mathcal{E}_{\!\scriptscriptstyle S}}{\mathcal{E}_{\!\scriptscriptstyle B}}}(t),\label{eq:comp}
\end{align}
and then we get -- see Eqs.(\ref{eq:hsb}), (\ref{eq:hsbee}), (\ref{eq:qsbee}) and (\ref{eq:bet}) --
\begin{align}
\widehat{Q}^{\mathit{I}}_{SB{\mathcal{E}_{\!\scriptscriptstyle S}}{\mathcal{E}_{\!\scriptscriptstyle B}}}(t) &=  T_{\leftarrow} e^{-i\int_{0}^t d s\widehat{H}^{\mathit{I}}_{SB{\mathcal{E}_{\!\scriptscriptstyle S}}{\mathcal{E}_{\!\scriptscriptstyle B}}}(s)},
\nonumber\\
\widehat{H}^{\mathit{I}}_{SB{\mathcal{E}_{\!\scriptscriptstyle S}}{\mathcal{E}_{\!\scriptscriptstyle B}}}(t) &= \widehat{H}_{S}(t)+ \sum^{\kappa}_{r=1} \widehat{A}_{S, r}(t) \otimes \widehat{F}^{\mathit{I}}_{B,r}(t)
+\widehat{V}^{\mathit{I}}_{S{\mathcal{E}_{\!\scriptscriptstyle S}}}(t),\label{eq:qisbee}
\end{align}
with (see Eq.(\ref{eq:bine}), but for ${\mathcal{E}_{\!\scriptscriptstyle S}}$ instead of ${\mathcal{E}_{\!\scriptscriptstyle B}}$)
\begin{eqnarray}
 \widehat{F}^{\mathit{I}}_{B,r}(t) &=& \widehat{Q}^{-1}_{B{\mathcal{E}_{\!\scriptscriptstyle B}}}(t) \widehat{F}_{B,r} \widehat{Q}_{B{\mathcal{E}_{\!\scriptscriptstyle B}}}(t)  \label{eq:vise}\\
 \widehat{V}^{\mathit{I}}_{S{\mathcal{E}_{\!\scriptscriptstyle S}}}(t) &=& i\sum^{m}_{j=1}  \sqrt{\gamma_{S,j}(t)}
\left(\widehat{L}_{S,j}(t) \otimes \widehat{b}^{\dag}_{in,{\mathcal{E}_{\!\scriptscriptstyle S}}}(t, j) -\widehat{L}^{\dag}_{S,j}(t)
\otimes \widehat{b}_{in,{\mathcal{E}_{\!\scriptscriptstyle S}}}(t, j)\right). \nonumber
\end{eqnarray}
The reduced open system state can be formally written by making explicit the Dyson series contained in Eq.(\ref{eq:qisbee}) 
(indeed, moving to the interaction
picture with respect to $\widehat{H}_{B{\mathcal{E}_{\!\scriptscriptstyle B}}}+\widehat{H}_{{\mathcal{E}_{\!\scriptscriptstyle S}}}$ does not affect the $S$ dynamics); because of Lemma \ref{lem:lem1} such a statement
can be referred to $\rho^{{\scriptscriptstyle (\mathrm{II})}}_S(t)$, see Eq.(\ref{eq:ug32}),
\begin{eqnarray}
&&\rho^{{\scriptscriptstyle (\mathrm{II})}}_S(t)=\rho^{{\scriptscriptstyle (\mathrm{III})}}_S(t) 
=\sum_{k,k'=0}^{\infty}(-i)^{k+k'}\int_0^t d t_{k} \int_0^{t_{k}} dt_{k-1}\ldots \int_0^{t_2} dt_{1}
  \int_0^t d t'_{k'} \int_0^{t'_{k'}} d t'_{k'-1}\ldots \int_0^{t'_2} dt'_{1}\nonumber\\
 &&\mbox{Tr}_{B{\mathcal{E}_{\!\scriptscriptstyle S}}{\mathcal{E}_{\!\scriptscriptstyle B}}}\left\{\widehat{H}^{\mathit{I}}_{SB{\mathcal{E}_{\!\scriptscriptstyle S}}{\mathcal{E}_{\!\scriptscriptstyle B}}}(t_{k} ) \ldots \widehat{H}^{\mathit{I}}_{SB{\mathcal{E}_{\!\scriptscriptstyle S}}{\mathcal{E}_{\!\scriptscriptstyle B}}}(t_{1})\rho_{SB{\mathcal{E}_{\!\scriptscriptstyle S}}{\mathcal{E}_{\!\scriptscriptstyle B}}}(0)
  \widehat{H}^{\mathit{I}}_{SB{\mathcal{E}_{\!\scriptscriptstyle S}}{\mathcal{E}_{\!\scriptscriptstyle B}}}(t'_{1}) \ldots   \widehat{H}^{\mathit{I}}_{SB{\mathcal{E}_{\!\scriptscriptstyle S}}{\mathcal{E}_{\!\scriptscriptstyle B}}}(t'_{k'} )\right\}.\label{eq:trbe}
\end{eqnarray}
But then, given the initial state in Eq.(\ref{eq:rho30}), with $\rho^{{\scriptscriptstyle (\mathrm{III})}}_{SB}(0) = \rho^{{\scriptscriptstyle (\mathrm{II})}}_{SB}(0) $ as in Eq.(\ref{eq:rsb0}), 
the structure of $\widehat{H}^{\mathit{I}}_{SB{\mathcal{E}_{\!\scriptscriptstyle S}}{\mathcal{E}_{\!\scriptscriptstyle B}}}(t)$ warrants that
$\rho^{{\scriptscriptstyle (\mathrm{III})}}_S(t)$ is fixed by $\widehat{H}_{S}(t)$, $\widehat{A}_{S,r}(t)$ and the multitime environmental correlators\footnote{Note that the initial state is a product state with respect to the partition $B \mbar {\mathcal{E}_{\!\scriptscriptstyle B}}$ vs ${\mathcal{E}_{\!\scriptscriptstyle S}}$, so that the ''cross correlators'' involving
both $B$ and ${\mathcal{E}_{\!\scriptscriptstyle S}}$ interaction operators factorize.} (implying the time arguments)
\begin{align}
C^{(B)}_{r_1, \ldots r_{k},r'_1, \ldots r'_{k'}} &= \mbox{Tr}_{B{\mathcal{E}_{\!\scriptscriptstyle B}}} \left\{ \widehat{F}^{\mathit{I}}_{B,r_{k}}(t_{k})\ldots\widehat{F}^{\mathit{I}}_{B,r_1}(t_{1})\left(\rho_B(0)\otimes
\ketbrasub{0}{0}{\mathcal{E}_{\!\scriptscriptstyle B}}\right)
\widehat{F}^{\mathit{I}}_{B,r'_1}(t'_{1})\ldots \widehat{F}^{\mathit{I}}_{B,r'_{k'}}(t'_{k'})\right\} \label{eq:cbjjj}\\
C^{({\mathcal{E}_{\!\scriptscriptstyle S}}, \dag...\dag)}_{r_1, \ldots r_{k},r'_1, \ldots r'_{k'}} &=\mbox{Tr}_{{\mathcal{E}_{\!\scriptscriptstyle S}}} 
\left\{ \widehat{b}^{(\dag)}_{in,{\mathcal{E}_{\!\scriptscriptstyle S}}}(t_{k},r_{k})\ldots \widehat{b}^{(\dag)}_{in,{\mathcal{E}_{\!\scriptscriptstyle S}}}(t_{1},r_{1}))\ketbrasub{0}{0}{\mathcal{E}_{\!\scriptscriptstyle S}}
\widehat{b}^{(\dag)}_{in,{\mathcal{E}_{\!\scriptscriptstyle S}}}(t'_{1},r'_1)\ldots \widehat{b}^{(\dag)}_{in,{\mathcal{E}_{\!\scriptscriptstyle S}}}(t'_{k'},r'_{k'})\right\}, \nonumber
\end{align}
where $C^{({\mathcal{E}_{\!\scriptscriptstyle S}}, \dag...\dag)}_{r_1, \ldots r_{k},r'_1, \ldots r'_{k'}}$ denotes the family 
of correlators obtained by considering 
every possible assignment of the $\dag$ operation to each input-field operator, i.e., each operator may appear either with or without a $\dag$.
As $\widehat{H}_{B{\mathcal{E}_{\!\scriptscriptstyle B}}}$ is at most quadratic in the creation and annihilation operators
-- see Eqs.(\ref{eq:hhee}), (\ref{eq:vvee}) and (\ref{eq:bet}) and recall the assumptions about $\widehat{H}_B$ and $\widehat{L}_{B,i}$-- 
and $\widehat{F}_{B,r}$ is by assumption linear, this is the case also for $\widehat{F}^{\mathit{I}}_{B,r}(t)$,
which, along with the Gaussianity of $\rho_B(0)$, ensures that we can apply the Wick's theorem to the multitime correlators 
$C^{(B)}_{r_1, \ldots r_{k},r'_1, \ldots r'_{k'}}$, which can be thus written in terms of the one- and two-time correlators only
(an analogous statement could be made for the $C^{({\mathcal{E}_{\!\scriptscriptstyle S}}, \dag...\dag)}_{r_1, \ldots r_{k},r'_1, \ldots r'_{k'}}$ correlators, but this is not needed for the proof).
Explicitly, $C^{(B)}_{r_1, \ldots r_{k},r'_1, \ldots r'_{k'}}$ is fixed by
\begin{align}
& \mbox{Tr}_{B{\mathcal{E}_{\!\scriptscriptstyle B}}} \left\{ \widehat{F}^{\mathit{I}}_{B,r}(t)\left(\rho_B(0)\otimes
\ketbrasub{0}{0}{\mathcal{E}_{\!\scriptscriptstyle B}}\right)\right\} \nonumber\\
& =  \mbox{Tr}_{B{\mathcal{E}_{\!\scriptscriptstyle B}}}  \left\{ \widehat{Q}^{-1}_{B{\mathcal{E}_{\!\scriptscriptstyle B}}}(t)\widehat{F}_{B,r}\widehat{Q}_{B{\mathcal{E}_{\!\scriptscriptstyle B}}}(t) \left(\rho_B(0)\otimes
\ketbrasub{0}{0}{\mathcal{E}_{\!\scriptscriptstyle B}}\right) \right\} \nonumber\\
 &= \Tr_B \left\{\widehat{F}_{B,r} e^{\mathcal{L}_B t}\left[
\rho_{B}(0)\right]\right\} = F^{{\scriptscriptstyle (\mathrm{II})}}_{B,r}(t), \label{eq:fb2t}
\end{align}
where in the second equality we used Lemma \ref{lem:lem2} -- see Eq.(\ref{eq:l2}) -- for $\widehat{X}_B = \mathbbm{1}_B$ and $\widehat{Y}_B = \widehat{F}_{B,r}$
and in the third we used the definition in Eq.(\ref{eq:1t}),
and by
\begin{eqnarray}
 &&\mbox{Tr}_{B{\mathcal{E}_{\!\scriptscriptstyle B}}} \left\{ \widehat{F}^{\mathit{I}}_{B,r}(t+s)\widehat{F}^{\mathit{I}}_{B,r'}(s)\left(\rho_B(0)\otimes
\ketbrasub{0}{0}{\mathcal{E}_{\!\scriptscriptstyle B}}\right)\right\} \nonumber\\
&& = \Tr_{B {\mathcal{E}_{\!\scriptscriptstyle B}}} \left\{\widehat{F}_{B,r}\widehat{Q}_{B{\mathcal{E}_{\!\scriptscriptstyle B}}}(t)\left[ \widehat{F}_{B,r'} \widehat{Q}_{B{\mathcal{E}_{\!\scriptscriptstyle B}}}(s)
\left(\rho_B(0)\otimes
\ketbrasub{0}{0}{\mathcal{E}_{\!\scriptscriptstyle B}}\right)\widehat{Q}^{-1}_{B{\mathcal{E}_{\!\scriptscriptstyle B}}}(s)\right] 
\widehat{Q}^{-1}_{B{\mathcal{E}_{\!\scriptscriptstyle B}}}(t)\right\}\nonumber\\
&&  = \Tr_B \left\{\widehat{F}_{B,r}e^{\mathcal{L}_{B}t}\left[ \widehat{F}_{B,r'} e^{\mathcal{L}_B s}\left[
\rho_{B}(0)\right]\right]\right\} = C_{r r'}^{{\scriptscriptstyle (\mathrm{II})}}(t+s,s), \label{eq:cjj2t}
\end{eqnarray}
where in the second equality we used Lemma \ref{lem:lem2} for $\widehat{X}_B = \widehat{F}_{B,r}$ and $\widehat{Y}_B = \widehat{F}_{B,r'}$
and in the third we used the definition in Eq.(\ref{eq:corru}). 

Consider now the configuration ${(\mathrm{IV})}$ of Lemma \ref{lem:lem3} and take the interaction picture with respect to $\widehat{H}_E + \widehat{H}_{{\mathcal{E}_{\!\scriptscriptstyle S}}}$, fixed by the unitary operator,
see Eq.(\ref{eq:seei}),
\begin{equation}\label{eq:dd4}
\widehat{U}^{\mathit{I}}_{SE{\mathcal{E}_{\!\scriptscriptstyle S}}}(t) = e^{i \left(\widehat{H}_E + \widehat{H}_{{\mathcal{E}_{\!\scriptscriptstyle S}}}\right)t}\widehat{U}_{SE{\mathcal{E}_{\!\scriptscriptstyle S}}}(t)
=  T_{\leftarrow} e^{-i\int_{0}^t d s\widehat{H}^{\mathit{I}}_{SE{\mathcal{E}_{\!\scriptscriptstyle S}}}(s)},
\end{equation}
with (as seen via the corresponding of Eq.(\ref{eq:comp}))
$$
\widehat{H}^{\mathit{I}}_{SE{\mathcal{E}_{\!\scriptscriptstyle S}}}(t) =\widehat{H}_{S}(t)+ \sum^{\kappa}_{r=1} \widehat{A}_{S, r}(t) \otimes \widehat{G}^{\mathit{I}}_{E,r}(t)
+\widehat{V}^{\mathit{I}}_{S{\mathcal{E}_{\!\scriptscriptstyle S}}}(t), \quad \widehat{G}^{\mathit{I}}_{E,r}(t) = e^{i \widehat{H}_{E} t}\widehat{G}_{E,r} e^{-i \widehat{H}_{E} t},
$$
where $\widehat{V}^{\mathit{I}}_{S{\mathcal{E}_{\!\scriptscriptstyle S}}}(t)$ is indeed the same as in Eq.(\ref{eq:vise}).
Because of Lemma \ref{lem:lem3}, $\rho^{{\scriptscriptstyle (\mathrm{I})}}_S(t) = \rho^{{\scriptscriptstyle (\mathrm{IV})}}_S(t)$, and then 
\begin{eqnarray}
&&\rho^{{\scriptscriptstyle (\mathrm{I})}}_S(t)=\rho^{{\scriptscriptstyle (\mathrm{IV})}}_S(t) =\sum_{k,k'=0}^{\infty}(-i)^{k+k'}\int_0^t d t_{k} \int_0^{t_{k}} dt_{k-1}\ldots \int_0^{t_2} dt_{1}
  \int_0^t d t'_{k'} \int_0^{t'_{k'}} d t'_{k'-1}\ldots \int_0^{t'_2} dt'_{1}\nonumber\\
 &&\mbox{Tr}_{SE{\mathcal{E}_{\!\scriptscriptstyle S}}}\left\{\widehat{H}^{\mathit{I}}_{SE{\mathcal{E}_{\!\scriptscriptstyle S}}}(t_{k} ) \ldots \widehat{H}^{\mathit{I}}_{SE{\mathcal{E}_{\!\scriptscriptstyle S}}}(t_{1})\rho_{SE{\mathcal{E}_{\!\scriptscriptstyle S}}}(0)
  \widehat{H}^{\mathit{I}}_{SE{\mathcal{E}_{\!\scriptscriptstyle S}}}(t'_{1}) \ldots   \widehat{H}^{\mathit{I}}_{SE{\mathcal{E}_{\!\scriptscriptstyle S}}}(t'_{k'} )\right\}, \label{eq:trbe2}
\end{eqnarray}
so that, given the initial state as in Eq.(\ref{eq:rho40}) with $\rho^{{\scriptscriptstyle (\mathrm{I})}}_{SE}(0)$ as in Eq.(\ref{eq:rse0}), 
the structure of $\widehat{H}^{\mathit{I}}_{SE{\mathcal{E}_{\!\scriptscriptstyle S}}}(t)$ ensures that the reduced open system dynamics
$\rho^{{\scriptscriptstyle (\mathrm{I})}}_S(t)$ is fixed by $\widehat{H}_{S}(t)$, $\widehat{A}_{S,r}(t)$ and the multitime environmental correlation 
functions
\begin{equation}\label{eq:c3j1}
C^{(E)}_{r_1, \ldots r_{k},r'_1, \ldots r'_{k'}} = \mbox{Tr}_{E} \left\{ \widehat{G}^{\mathit{I}}_{E,r_{k}}(t_{k})\ldots\widehat{G}^{\mathit{I}}_{E,r_1}(t_{1})\rho_E(0)
\widehat{G}^{\mathit{I}}_{E,r'_1}(t'_{1})\ldots \widehat{G}^{\mathit{I}}_{E,r'_{k'}}(t'_{k'})\right\}
\end{equation}
along with the same $C^{({\mathcal{E}_{\!\scriptscriptstyle S}}, \dag...\dag)}_{r_1, \ldots r_{k},r'_1, \ldots r'_{k'}}$ as in Eq.(\ref{eq:cbjjj}).
Finally, the assumed Gaussianity of $\rho_E(0)$, up to quadratic dependence of $\widehat{H}_{E}$ and linear dependence of $\widehat{G}_{E,r}$
on the creation and annihilation operators
allow us to express $C^{(E)}_{r_1, \ldots r_{k},r'_1, \ldots r'_{k'}} $ in terms of the one- and two-time correlators, namely,
\begin{eqnarray}
 \mbox{Tr}_{E} \left\{ \widehat{G}^{\mathit{I}}_{E,r}(t)\rho_E(0)\right\}  &=&  G^{{\scriptscriptstyle (\mathrm{I})}}_{E,r}(t), \nonumber \\
 \mbox{Tr}_{E} \left\{ \widehat{G}^{\mathit{I}}_{E,r}(t+s)\widehat{G}^{\mathit{I}}_{E,r}(s)\rho_E(0)\right\} &=& C_{r r'}^{{\scriptscriptstyle (\mathrm{I})}}(t+s,s)
\end{eqnarray} 
where in the first equality we used the definition in Eq.(\ref{eq:1t}) and in the second the one in Eq.(\ref{eq:corru}).\\

Summarizing, $\rho^{{\scriptscriptstyle (\mathrm{II})}}_S(t)$ is fixed by $\widehat{H}_{S}(t), \widehat{A}_{S,r}(t), F^{{\scriptscriptstyle (\mathrm{II})}}_{B,r}(t)$ and $C_{r r'}^{{\scriptscriptstyle (\mathrm{II})}}(t+s,s)$, 
along with $C^{({\mathcal{E}_{\!\scriptscriptstyle S}}, \dag...\dag)}_{r_1, \ldots r_{k},r'_1, \ldots r'_{k'}}$, via Eq.(\ref{eq:trbe}) and the Wick's theorem for bosonic fields applied to Eq.(\ref{eq:cbjjj}),
and $\rho^{{\scriptscriptstyle (\mathrm{I})}}_S(t)$ is fixed, \emph{in the same way}, 
by $\widehat{H}_{S}(t), \widehat{A}_{S,r}(t)$, $G^{{\scriptscriptstyle (\mathrm{I})}}_{E,r}(t)$ and $C_{r r'}^{{\scriptscriptstyle (\mathrm{I})}}(t+s,s)$,
along with $C^{({\mathcal{E}_{\!\scriptscriptstyle S}}, \dag...\dag)}_{r_1, \ldots r_{k},r'_1, \ldots r'_{k'}}$, via Eq.(\ref{eq:trbe2}) and the Wick's theorem for bosonic fields applied to Eq.(\ref{eq:c3j1});
from this, the implication in Eq.(\ref{eq:impl}) immediately follows.
\unskip\nobreak\hfill $\square$\\

\end{document}